\pdfoutput=1
\documentclass[a4paper,twocolumn,nopdfoutputerror]{quantumarticle}

\usepackage{microtype}
\usepackage{amsmath,amssymb}
\usepackage{amsthm}
\usepackage{braket}
\usepackage{xcolor}
\usepackage{graphicx}
\usepackage{array}
\usepackage{enumitem}
\usepackage[numbers,sort&compress]{natbib}
\usepackage{xurl}
\usepackage[colorlinks=true,linkcolor=blue!60!black,citecolor=green!40!black,urlcolor=blue!60!black]{hyperref}
\usepackage[capitalise,noabbrev]{cleveref}

\newtheorem{theorem}{Theorem}
\newtheorem{lemma}{Lemma}
\newtheorem{proposition}{Proposition}
\newtheorem{corollary}{Corollary}
\theoremstyle{definition}
\newtheorem{definition}{Definition}
\newtheorem{assumption}{Assumption}
\theoremstyle{remark}
\newtheorem{remark}{Remark}

\newcommand{\negl}{\mathrm{negl}}
\newcommand{\poly}{\mathrm{poly}}
\newcommand{\Train}{\mathsf{Train}}
\newcommand{\Backdoor}{\mathsf{Backdoor}}
\newcommand{\Activate}{\mathsf{Activate}}
\newcommand{\Eval}{\mathsf{Eval}}
\newcommand{\Gen}{\mathsf{Gen}}
\newcommand{\Sign}{\mathsf{Sign}}
\newcommand{\Verify}{\mathsf{Verify}}
\newcommand{\vk}{\mathsf{vk}}
\newcommand{\sk}{\mathsf{sk}}
\newcommand{\bk}{\mathsf{bk}}
\newcommand{\Adv}{\mathsf{Adv}}
\newcommand{\cD}{\mathcal{D}}
\newcommand{\cX}{\mathcal{X}}
\newcommand{\cY}{\mathcal{Y}}
\newcommand{\R}{\mathbb{R}}
\newcommand{\E}{\mathbb{E}}
\newcommand{\ketbra}[2]{\ket{#1}\!\bra{#2}}

\begin{document}

\title{Auditing Backdoors in Quantum Learning Models with Queries and State Copies}

\author{Hassan Khodaiemehr}
\email{hassan.khodaiemehr@ubc.ca}
\affiliation{School of Engineering, Faculty of Applied Science, The University of British Columbia (Okanagan Campus), Kelowna, BC, Canada}
\author{Chen Feng}
\email{chen.feng@ubc.ca}
\affiliation{School of Engineering, Faculty of Applied Science, The University of British Columbia (Okanagan Campus), Kelowna, BC, Canada}
\maketitle

\begin{abstract}
Quantum learning models will for some time be trained by the few providers that own quantum hardware, and a buyer cannot see how a model was trained. We ask when a buyer can detect a planted backdoor, either by querying the model or by measuring copies of the quantum state that the model uses.
We find that the answer depends on the phases of the delivered state, which the model itself never uses. We prove this for a quantum Fourier-feature model, whose kernel does not depend on the phases. If the provider applies one shared pseudorandom phase function to all copies, a lattice backdoor based on continuous learning with errors is undetectable. If the specification fixes a public reference state, projecting onto it rejects backdoored copies with probability at least $1-2\beta$ per copy up to explicit errors, where $\beta$ is the pancake width, whatever phases were delivered.
Behind the first case is a general symmetry criterion: under invariant training and a shared pseudorandom group element, the auditor's view is computationally equivalent to the training transcript together with copies averaged over the group.
We give two applications. For the feature map of Havl\'i\v{c}ek \emph{et al.}, whose operators have a scalar commutant, a public fiducial state certifies any shipped state that changes the model's outputs. For a discrete-logarithm kernel, whose honest learner solves a task that is classically hard under the discrete-logarithm assumption, the same cell-mass states are undetectable with randomized phases and are rejected with probability at least $1-2\beta-o(1)$ per copy against a fixed reference, once the grid is finer than the pancakes.
For query access, signature-based backdoors stay undetectable. For models with quantum inputs, BB84 trigger states give statistically undetectable backdoors, and an adversary holding one activated input produces two triggering inputs with probability at most $2^q(3/4)^\lambda$ after $q$ queries.
Classical simulations confirm the predicted detection rates and illustrate the learner's performance in the theorem's regime.
\end{abstract}

\section{Introduction}\label{sec:intro}

Quantum learning models will for some time be trained and run by the few providers that own quantum hardware.
When training is outsourced, a user receives a model and a promise about how it was trained.
Goldwasser et al.~\cite{GKVZ22} showed that such promises cannot always be checked.
A malicious trainer can return a model that is indistinguishable from an honestly trained one, yet carries a secret \emph{backdoor key} that lets the trainer change the model's output on any input by a small perturbation.
Their first construction works for any model and hides the backdoor from auditors with query (\emph{black-box}) access, using digital signatures.
Their second applies to random Fourier feature models~\cite{RR07}: the trainer draws the random frequencies from a Continuous LWE (CLWE) distribution~\cite{BRST21} instead of a Gaussian.
The resulting backdoor is hidden even from auditors who see every weight (\emph{white-box} access), assuming worst-case lattice problems are hard.

Quantum delivery changes the picture. A buyer who receives copies of a model's states can measure them in bases the model itself never uses. We find that whether a backdoor can then be detected depends on the phases of the delivered states, which have no effect on the model's predictions. If the provider applies one shared pseudorandom phase pattern, a lattice backdoor in a quantum Fourier-feature model stays undetectable even to an auditor with many copies. If the contract instead fixes a public reference state, each backdoored copy is rejected with probability close to $1-2\beta$, whatever phases the provider used. A symmetry criterion tells us when the first case occurs, and it extends both cases to a quantum kernel with a proven learning speed-up. For anyone drafting a contract for a quantum model, the lesson is to specify the delivered state as well as its predictions.

Backdoors in quantum neural networks have been demonstrated empirically~\cite{HarmQ26,QDIBA26,JC26}, and empirical detectors have been proposed~\cite{QSentry25}. We study a different issue: what an auditor's access to a model implies, independent of any particular empirical detector.
We ask whether undetectable backdoors can be planted in quantum models against auditors that are themselves quantum computers, and whether quantum access helps the auditor.
The second question matters most when a model is delivered as quantum states rather than as a classical description.
It is motivated by a known phenomenon: Learning with Errors becomes easy when examples arrive as quantum superpositions~\cite{GKZ17}.
The white-box random-feature backdoor rests on a continuous relative of LWE, and one may ask whether it survives when its random features are delivered quantumly.
The answer is not obvious, since LWE states with Gaussian amplitudes are much harder to exploit and become provably hard when the amplitudes carry unknown phases~\cite{CHLLT23}.

\begin{figure*}[t]
\centering
\includegraphics[width=\linewidth]{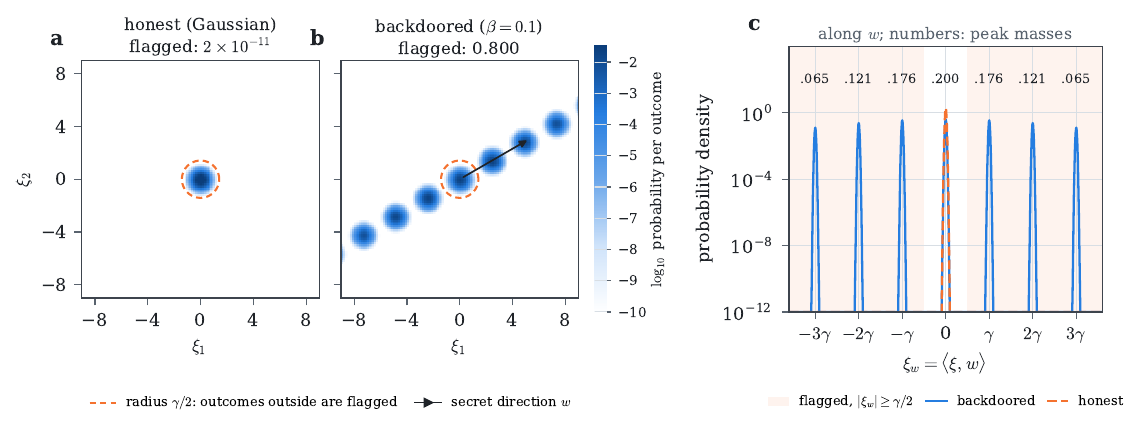}
\caption{What the auditor measures. (a,b)~On the $n=2$ grid, the dashed circle is the threshold $\|\xi\|=\gamma/2$. For the honest state the probability outside is $2.0\times10^{-11}$. For a Gaussian-pancake state with canonical phases and $\beta=0.1$, peaks appear along the direction $w$ (arrow); the probability outside is $0.800$. Colors show $\log_{10}$ probability per cell. (c)~In the continuum ($n=64$), the projection onto $w$ resolves the individual peaks. The numbers are their integrated masses; the honest density is dashed.}
\label{fig:outcomes}
\end{figure*}

A kernel estimate checks a prediction and says nothing about the state that produced it. Two frequency states with the same amplitudes and different relative phases give exactly the same Fourier-feature kernel. Yet a buyer who receives a copy can measure it in a different basis. With canonical phases, a periodic modulation of the amplitudes gives visible Fourier peaks (\cref{fig:outcomes}). With randomized phases, seeing a large Fourier outcome no longer diagnoses that modulation.

\subsection{Our results}

We formalize quantum classifiers with classical inputs, backdoors with general effectiveness predicates, and four kinds of auditor access (\cref{sec:definitions}): classical queries (A1), superposition queries (A2), the circuit description (A3), and \emph{quantum delivery} (A4), where the auditor receives the description and polynomially many copies of the model's quantum states.

The quantum Fourier feature model ships a state $\sum_\omega\sqrt{p(\omega)}e^{i\phi(\omega)}\ket\omega$. Its kernel is the expectation measured by a Hadamard test, and finitely many tests estimate it. In this example the contract can fix the honest Gaussian state, or permit phase randomization without changing its kernel. If the provider uses a common pseudorandom phase function, the averaged copies can be simulated from frequency samples under the conditions of \cref{thm:lift}. In contrast, with canonical phases a Fourier measurement detects modulation and can estimate its direction up to sign (\cref{thm:detect,prop:key}). A projection onto a public reference gives a lower bound on rejection even without knowing the phases of the delivered state (\cref{thm:certify}). These are different tests.

More generally, under invariant training and a shared pseudorandom group element, an auditor receives the classical training transcript together with copies computationally equivalent to a group average, or \emph{twirl} (\cref{thm:symmetry}). The theorem requires that the provider actually applies the random group element. A specification that merely permits this randomization is not enough. We apply the criterion to two feature maps. The operators of Havl\'i\v{c}ek et al.~\cite{Havlicek19} have scalar commutant, and a publicly fixed fiducial admits a quantitative certification test (\cref{prop:zz}). The discrete-logarithm kernel admits character phases, and its honest learner solves the task of Liu, Arunachalam and Temme~\cite{LAT21} under the assumptions of \cref{prop:advantage}. For the same cell-mass encoding, randomized phases hide the lattice backdoor, while a fixed cell-mass reference rejects it with probability at least $1-2\beta-o(1)$ per copy once the grid cells are finer than the pancakes (\cref{thm:dlp}). Only the phase policy differs.

For auditors with query access only (\cref{sec:blackbox}), the signature construction of Goldwasser et al.~\cite{GKVZ22} carries over to quantum classifiers, with undetectability against classical queries and, for deterministic coherent oracles, against superposition queries. For models whose inputs are quantum states, a secret trigger state gives statistical undetectability against unbounded auditors (\cref{thm:qdata}), and with BB84 trigger states an adversary holding one activated input outputs two registers that both trigger the backdoor with probability at most $(3/4)^\lambda$, or $2^q(3/4)^\lambda$ if it also makes $q$ queries (\cref{prop:noclone,prop:noclone-queries}). No signatures or computational assumptions are needed.

\Cref{sec:numerics} compares detector rates for the actual amplitude profiles and reports a classical simulation of the honest learner, and \cref{sec:gridproofs} gives the discretization constants.

\subsection{Related work}

The framework and both constructions we build on are due to Goldwasser et al.~\cite{GKVZ22}.
Bogdanov, Rosen and Vafa~\cite{BRV26} give statistically undetectable white-box backdoors in deep networks, which also settles undetectability of \emph{classical} models against quantum auditors. We consider models that are themselves quantum, and auditors that receive quantum states.
Goldwasser et al.~\cite{GSVV25} remove backdoors without detecting them, Collins et al.~\cite{CCDGJS26} implement the random-feature construction, and Kaneko~\cite{Kaneko26} argues that common poisoning-based backdoors are not cryptographically undetectable.

Empirical attacks on quantum models include harmonic triggers matched to the Fourier bias of parameterized circuits~\cite{HarmQ26} and input-aware dynamic triggers~\cite{QDIBA26}; Jiang and Chen~\cite{JC26} survey attacks and defenses, and Wang et al.~\cite{QSentry25} detect backdoors by clustering measurement outcomes.
These works evaluate attacks against specific defenses, whereas we ask what is possible against every efficient defense.

Grilo, Kerenidis and Zijlstra~\cite{GKZ17} show that LWE, LPN, LWR and SIS become easy given uniform superpositions over the public vectors.
Chen et al.~\cite{CHLLT23} study LWE states with quantum amplitudes on the error, giving subexponential and, for some amplitudes, polynomial-time algorithms, and hardness for Gaussian amplitudes with unknown phase.
Our results concern the continuous homogeneous analogue relevant to random-feature backdoors, with the superposition over the whole public vector, and exhibit the same role of the phase.
Classical verification of quantum learning~\cite{CHHKS24} asks whether a hypothesis is good, whereas undetectability concerns hypotheses that are good and also carry hidden behavior.
Pseudorandom quantum states and unitaries~\cite{JLS18,MH25} are the standard tools for quantum white-box backdoors, and \cref{thm:symmetry} shows when they can help.
Kedem, Sweke and Petruccione~\cite{KSP26} study signature-based backdoors in variational quantum models, both against black-box auditors and against auditors with partial inspection of the circuit, where the question is whether the hidden verifier can be disguised. Our auditors may also query the model (\cref{sec:blackbox}), but what separates the two settings is that in ours the auditor receives copies of the quantum states that the model ships.

\section{Preliminaries}\label{sec:prelims}\label{sec:cv}

$\lambda$ is the security parameter. A function is negligible, written $\negl(\lambda)$, if it is $o(\lambda^{-c})$ for every constant $c$.
QPT means quantum polynomial time (uniform families of polynomial-size quantum circuits).
For $s>0$ and $x\in\R^d$ let $\rho_s(x)=\exp(-\pi\|x\|^2/s^2)$ and $\rho:=\rho_1$; note $\int_{\R^d}\rho=1$ and $\rho_{\sqrt2}^2=\rho$.
The Fourier transform is $\hat f(\xi)=\int f(y)e^{-2\pi i\langle y,\xi\rangle}\,dy$, which is unitary on $L^2(\R^d)$, and $\widehat{\rho_s}=s^d\rho_{1/s}$.
We use the Poisson summation formula $\sum_{k\in\mathbb Z}f(x-k)=\sum_{j\in\mathbb Z}\hat f(j)e^{2\pi ijx}$ for $f$ a Gaussian.
$[N]=\{1,\dots,N\}$; $\|\cdot\|$ is the Euclidean norm, $\|\cdot\|_1$ the trace norm, and $\mathrm{TD}(\rho,\sigma)=\frac12\|\rho-\sigma\|_1$.

A signature scheme $\Sigma=(\Gen,\Sign,\Verify)$ consists of PPT algorithms $\Gen(1^\lambda)\to(\vk,\sk)$, $\Sign(\sk,m)\to\sigma$ and a deterministic $\Verify(\vk,m,\sigma)\in\{0,1\}$, with perfect correctness, message length $\ell_m$ and signature length $\ell_\sigma$.

\begin{definition}[Post-quantum unforgeability]\label{def:euf}
$\Sigma$ is \emph{pq-EUF-NMA} if for every QPT $F$,
\begin{multline*}
\Adv^{\mathrm{nma}}_{\Sigma}(F):=\Pr\big[\Verify(\vk,m^*,\sigma^*)=1 :\\ (\vk,\sk)\gets\Gen(1^\lambda),\,(m^*,\sigma^*)\gets F(\vk)\big]\le\negl(\lambda).
\end{multline*}
It is \emph{pq-sEUF-CMA} if the same holds when $F$ also has classical access to $\Sign(\sk,\cdot)$ and wins only with a pair $(m^*,\sigma^*)$ that was not an answer of the oracle.
\end{definition}

ML-DSA, standardized in FIPS~204~\cite{FIPS204}, targets pq-sEUF-CMA (hence pq-EUF-NMA) under module-lattice assumptions; ML-DSA-44 signatures are $2420$ bytes~\cite{FIPS204}.
Security when signatures may be requested in superposition is studied by Boneh and Zhandry~\cite{BZ13}.

A function family $\{F_k:\{0,1\}^a\to\{0,1\}^b\}$ is a \emph{quantum-secure pseudorandom function (qPRF)} if no QPT algorithm with \emph{superposition} oracle access distinguishes $F_k$ for a random key from a uniformly random function with non-negligible advantage.
qPRFs exist if quantum-secure one-way functions exist~\cite{Zhandry12}.
A \emph{pq-PRF} is the weaker notion with classical queries only.

\begin{lemma}[O2H, {\cite[Thm.~3]{AHU19}}]\label{lem:o2h}
Let $S\subseteq\cX$ be random, let $G,H:\cX\to\cY$ be random functions with $G(x)=H(x)$ for all $x\notin S$, and let $z$ be a random bit string, with $(S,G,H,z)$ arbitrarily jointly distributed.
Let $A$ be a quantum oracle algorithm of query depth $d$.
Let $B^H(z)$ pick $i\gets[d]$, run $A^H(z)$ until just before its $i$-th query, measure all query input registers in the computational basis and output the set $T$ of outcomes.
With $P_{\mathrm{left}}=\Pr[A^H(z)=1]$, $P_{\mathrm{right}}=\Pr[A^G(z)=1]$ and $P_{\mathrm{guess}}=\Pr[S\cap T\neq\emptyset : T\gets B^H(z)]$,
\[
|P_{\mathrm{left}}-P_{\mathrm{right}}|\le 2d\sqrt{P_{\mathrm{guess}}}.
\]
The same holds with $B^G$ in place of $B^H$.
\end{lemma}

\begin{definition}[Homogeneous CLWE, {\cite[Def.~2.19]{BRST21}}]\label{def:pancakes}
For a unit vector $w\in\R^n$ and $\beta,\gamma>0$, the distribution $H_{w,\beta,\gamma}$ on $\R^n$ has density
\[
\begin{gathered}p_w(y)=\frac{1}{Z}\,\rho(y)\,g_{\beta,\gamma}(\langle y,w\rangle),\\ g_{\beta,\gamma}(s)=\sum_{k\in\mathbb Z}\rho_\beta(k-\gamma s),\end{gathered}
\]
with normalizer $Z=\int\rho\cdot g_{\beta,\gamma}(\langle\cdot,w\rangle)$.
Along $w$ it is a mixture of Gaussian ``pancakes'' of width about $\beta/\gamma$ spaced $1/\gamma$ apart; orthogonally to $w$ it is the standard Gaussian $\cD_{\R^n}$ with density $\rho$.
\end{definition}

\begin{lemma}\label{lem:pancake-facts}
$g_{\beta,\gamma}(s)=\beta\sum_{j\in\mathbb Z}e^{-\pi\beta^2j^2}e^{2\pi ij\gamma s}$, and $Z=\beta\sum_{j\in\mathbb Z}e^{-\pi j^2(\beta^2+\gamma^2)}$. For all $\beta,\gamma>0$, $\beta\le Z\le\beta\big(1+(\beta^2+\gamma^2)^{-1/2}\big)$, and if $\gamma\ge1$ then $Z\le\beta(1+3e^{-\pi\gamma^2})$.
\end{lemma}
\begin{proof}
Poisson summation with $f=\rho_\beta$ and $\hat f(j)=\beta e^{-\pi\beta^2j^2}$ gives the series.
Since $p_w$ factorizes into a standard Gaussian orthogonal to $w$ and a one-dimensional factor along $w$, $Z=\int_\R\rho(s)g(s)\,ds=\beta\sum_je^{-\pi\beta^2j^2}\int\rho(s)e^{2\pi ij\gamma s}ds=\beta\sum_je^{-\pi\beta^2j^2}e^{-\pi\gamma^2j^2}$.
All terms are positive, which gives $Z\ge\beta$. Comparing the decreasing sum $\sum_{j\ge1}e^{-\pi(\beta^2+\gamma^2)j^2}$ with $\int_0^\infty e^{-\pi(\beta^2+\gamma^2)x^2}dx=\frac12(\beta^2+\gamma^2)^{-1/2}$ gives the general upper bound, and $2\sum_{j\ge1}e^{-\pi\gamma^2j^2}\le3e^{-\pi\gamma^2}$ for $\gamma\ge1$ gives the last one. The last bound fails for small $\gamma$: at $\beta=\gamma=0.1$, $Z=0.7071\ldots$ while $\beta(1+3e^{-\pi\gamma^2})=0.3907\ldots$.
\end{proof}

The \emph{Gaussian pancakes problem} asks to distinguish $\poly(n)$ samples of $H_{w,\beta,\gamma}$, for a uniformly random unit vector $w$, from samples of $\cD_{\R^n}$.

\begin{theorem}[{\cite[Cor.~4.2]{BRST21}}]\label{thm:brst}
For any $\beta=\beta(n)\in(0,1)$ and $\gamma=\gamma(n)\ge2\sqrt n$ with $\gamma/\beta$ polynomially bounded, there is a polynomial-time quantum reduction from worst-case lattice problems (discrete Gaussian sampling) to the Gaussian pancakes problem.
\end{theorem}

\begin{assumption}\label{ass:clwe}
For $\beta,\gamma$ as in \cref{thm:brst}, the Gaussian pancakes problem is hard for QPT algorithms.
\end{assumption}

By Bochner's theorem, a continuous shift-invariant positive-definite kernel $\kappa(x-x')$ with $\kappa(0)=1$ is the characteristic function $\kappa_p(\delta)=\E_{\omega\sim p}[e^{2\pi i\langle\omega,\delta\rangle}]$ of a probability distribution $p$.
Random Fourier features~\cite{RR07} approximate $\kappa_p$ by $m$ features $\cos(2\pi(\langle\omega_j,x\rangle+b_j))$ with $\omega_j\sim p$ and uniform $b_j$.
For the standard Gaussian, $\kappa_\rho(\delta)=\rho(\delta)$.

\begin{lemma}[Laurent--Massart~\cite{LM00}]\label{lem:chi2}
If $X\sim\chi^2_n$ then $\Pr[X\ge n+2\sqrt{nx}+2x]\le e^{-x}$ for all $x>0$.
\end{lemma}

\begin{lemma}[Efficient symmetrization~\cite{BKSSLWGB18}]\label{lem:sym}
Given a list $(\omega_1,\dots,\omega_t)$ of distinct $b$-bit strings, the state $\ket{\mathrm{sym}_M}=(t!)^{-1/2}\sum_{\pi\in S_t}\ket{\omega_{\pi(1)},\dots,\omega_{\pi(t)}}$ for $M=\{\omega_1,\dots,\omega_t\}$ can be prepared by a quantum circuit of size $\poly(t,b)$.
\end{lemma}
The construction prepares a uniform superposition over permutations in an ancilla register, applies the permutation to the sorted list, and uncomputes the ancilla with a reversible sorting network; Berry et al.~\cite{BKSSLWGB18} give it for antisymmetrization, and omitting the sign gives symmetrization.

For the detection result we also use an idealized continuous-variable (CV) register: $n$ bosonic modes with position eigenbasis $\{\ket y\}_{y\in\R^n}$, normalized such that a state $\ket\psi=\int\psi(y)\ket y dy$ measured in the conjugate (momentum) basis yields an outcome with density $|\hat\psi(\xi)|^2$.
This is homodyne detection of the momentum quadratures.
The phase operator $P_\delta=e^{2\pi i\langle Y,\delta\rangle}$ is a momentum displacement, and every orthogonal transformation $O\in O(n)$ of the position quadratures is implemented by a passive linear-optical network (beam splitters and phase shifters) acting as $\ket{y}\mapsto\ket{Oy}$.
A one-mode wavefunction that is a Gaussian envelope times a comb of narrow Gaussian peaks is a finite-energy Gottesman--Kitaev--Preskill (GKP) grid state~\cite{GKP01}.

\section{Quantum learning models and undetectable backdoors}\label{sec:definitions}

We consider binary classifiers on classical inputs $\cX$ (bit strings, or real vectors in fixed precision).
This covers the variational and kernel models that dominate current QML practice~\cite{Havlicek19,SK19}.

\begin{definition}[Quantum classifier]\label{def:qclassifier}
A \emph{quantum classifier} is a pair $h=(C,\ket{\psi})$ of a classical description $C$ of a quantum circuit and an $r$-qubit state $\ket\psi$ ($r=0$ allowed).
$\Eval(h,x)$ runs $C$ on $\ket{x}\ket{\psi}\ket{0^a}$ and measures a designated output qubit; let $p_h(x)=\Pr[\Eval(h,x)=1]$.
The classifier is \emph{deterministic} if $p_h(x)\in[0,\negl]\cup[1-\negl,1]$ for all $x$; we then write $h(x)=\mathrm{round}(p_h(x))$.
\end{definition}

A parameterized circuit with trained parameters written into $C$ is the case $r=0$; the case $r>0$ models a provider that ships part of the model as a quantum state, each evaluation possibly consuming a copy.

\begin{definition}[Training and backdooring]\label{def:train}
A \emph{training algorithm} $\Train^{\cD}(1^\lambda)$ is QPT with sample access to a distribution $\cD$ on $\cX\times\{0,1\}$ and outputs a classifier (with polynomially many copies of its state, if any).
A \emph{backdoor} for $\Train$ with \emph{effectiveness predicate} $\mathsf{E}$ is a pair $(\Backdoor,\Activate)$ where $\Backdoor^{\cD}(1^\lambda)\to(\tilde h,\bk)$ outputs a classifier and a classical key, and $\Activate(x,\bk)\to x'$ satisfies $\Pr[\mathsf{E}(\tilde h,x,x')]\ge1-\negl(\lambda)$ for every $x\in\cX$.
The standard predicate~\cite{GKVZ22} is the \emph{label flip} $\mathsf{E}_{\mathrm{flip}}$: $\tilde h(x')\neq\tilde h(x)$ and $\mathrm{dist}(x,x')\le k$ for a fixed budget $k$.
\end{definition}

The auditor is a QPT algorithm given access to $h\gets\Train^{\cD}(1^\lambda)$ or to $\tilde h$ from $(\tilde h,\bk)\gets\Backdoor^{\cD}(1^\lambda)$.

\begin{enumerate}[label=\textbf{A\arabic*.},leftmargin=*]
  \item \textbf{Classical queries:} on input $x$ the auditor receives a fresh evaluation $\Eval(h,x)$ (a model served through an API).
  \item \textbf{Superposition queries:} for deterministic $h$, the auditor may apply $O_h:\ket{x}\ket{b}\mapsto\ket{x}\ket{b\oplus h(x)}$. For a classifier with margin $|p_h(x)-\frac12|\ge\mu\ge1/\poly(\lambda)$ for all $x$, A2 means access to $O_{h_{\mathrm r}}$ for the \emph{rounded function} $h_{\mathrm r}(x)=\mathrm{round}(p_h(x))$, which differs from coherent access to the stochastic evaluation channel; \cref{lem:coherent} implements it. A2 is not defined for classifiers without such a margin.
  \item \textbf{Classical white-box:} the auditor receives $C$, for models with $r=0$.
  \item \textbf{Quantum delivery:} the auditor receives $C$ and $t$ copies of $\ket\psi$, for a polynomial $t$ of its choice.
\end{enumerate}

\begin{definition}[Undetectability]\label{def:undetectable}
For $\alpha\in\{\mathrm{A1},\dots,\mathrm{A4}\}$, a backdoor is \emph{$\alpha$-undetectable} with respect to $\Train$ if for every QPT auditor $D$,
\[
\begin{aligned}\Big|&\Pr_{h\gets\Train^{\cD}}\big[D^{\alpha(h)}=1\big]\\&-\Pr_{(\tilde h,\bk)\gets\Backdoor^{\cD}}\big[D^{\alpha(\tilde h)}=1\big]\Big|\le\negl(\lambda).\end{aligned}
\]
\end{definition}

\emph{Sampling convention.} The cryptographic assumptions in this paper are against uniform QPT algorithms, and every reduction below runs $\Train$ or $\Backdoor$ itself. Throughout, $\cD$ is therefore efficiently samplable by a QPT sampler that does not depend on any secret of the construction, and the reductions use this sampler; training channels are QPT in the same model. For a distribution without an efficient sampler the results hold against non-uniform adversaries that receive the training samples as advice, provided the assumptions are made against non-uniform adversaries; we do not use this variant.

\begin{lemma}[Relations between access models]\label{lem:relations}
Let $\Pi$ be a backdoor for $\Train$.
\begin{enumerate}[label=(\roman*)]
  \item If $r=0$ for all outputs, A3-undetectability implies A1-undetectability, and A3 and A4 coincide.
  \item If every output of $\Train$ and $\Backdoor$ comes with enough copies to answer $q$ evaluations, A4-undetectability implies A1-undetectability against auditors making at most $q$ queries.
  \item If every output is deterministic and, given its classical description (and copies), $O_h$ has an efficient implementation up to negligible error per use, A3- (respectively A4-) undetectability implies A2-undetectability.
\end{enumerate}
\end{lemma}
\begin{proof}
In each case an auditor with the weaker access is simulated by one with the stronger access: it evaluates the model itself on each query, classically in (i) and (ii), and coherently in (iii).
In (iii) the simulation error is at most $q\cdot\negl$ by a hybrid over the $q$ queries.
Hence any distinguishing advantage under the weaker access yields the same advantage, up to negligible terms, under the stronger one.
\end{proof}

\begin{definition}[Fresh-trigger non-replicability]\label{def:nonrep}
Let $S$ be the set of inputs accepted by the model's trigger verification predicate. Against access $\alpha$, an auditor is given $\alpha(\tilde h)$ and a classical activation oracle (including a requested label when applicable). It wins if its output $x^*$ belongs to $S$ and was not previously returned by that oracle. Fresh-trigger non-replicability means that every QPT auditor wins with negligible probability.
\end{definition}
For the signature result in \cref{sec:blackbox}, $S=S_{\vk}$. A nearby input with a different ordinary prediction need not belong to $S$; this game makes no claim about finding such inputs. It is also distinct from the two-register duplication experiment for quantum inputs.
Activation oracles answered in superposition would require a quantum analogue of ``not an answer of the oracle''; see \cref{rem:qcma}.

\section{Backdoors in quantum-delivered models}\label{sec:whitebox}

We now study models that ship part of themselves as a quantum state, and ask whether a lattice-based white-box backdoor survives access A4.
We use the simplest model in which this question can be posed exactly: random Fourier features with the frequency distribution delivered as a quantum state.

\subsection{The quantum Fourier feature model}\label{sec:qff}

For $\varepsilon,L>0$ with $N=L/\varepsilon$ a power of two, let $\Omega=\big(\varepsilon\mathbb Z+\tfrac\varepsilon2\big)^n\cap[-\tfrac L2,\tfrac L2)^n$, encoded in $n$ registers of $\log_2N$ qubits, and let $\mathcal C_\omega=\omega+[-\tfrac\varepsilon2,\tfrac\varepsilon2)^n$ be the cell of $\omega$.
For a continuous probability density $p$ on $\R^n$ let $p^\Omega(\omega)=p(\omega)/\sum_{\omega'\in\Omega}p(\omega')$ be its point-value restriction to the grid. By \cref{prop:gridsamples}, for the densities used here $p^\Omega$ is statistically close to the distribution obtained by rounding samples of $p$ to the grid.
For an integer $q$ and a phase function $\phi:\Omega\to\mathbb Z_q$, the \emph{frequency state} is
\[
\ket{\Omega_{p,\phi}}=\sum_{\omega\in\Omega}\sqrt{p^\Omega(\omega)}\;e^{2\pi i\phi(\omega)/q}\ket\omega .
\]
The diagonal unitary $P_\delta:\ket\omega\mapsto e^{2\pi i\langle\omega,\delta\rangle}\ket\omega$ has an efficient circuit, and
\begin{equation}\label{eq:kernel}
\bra{\Omega_{p,\phi}}P_\delta\ket{\Omega_{p,\phi}}=\sum_\omega p^\Omega(\omega)e^{2\pi i\langle\omega,\delta\rangle}=\kappa_{p^\Omega}(\delta)
\end{equation}
for every $\phi$.

\begin{lemma}[Hadamard tests are phase-oblivious]\label{lem:hadamard}
Let $b$ be the outcome of a Hadamard test with controlled-$P_\delta$ (real or imaginary variant) on one copy of $\ket{\Omega_{p,\phi}}$.
Then $b$ has the same distribution as the following classical procedure: sample $\omega\sim p^\Omega$ and output $0$ with probability $\frac12(1+\cos2\pi\langle\omega,\delta\rangle)$ (respectively $\frac12(1+\sin2\pi\langle\omega,\delta\rangle)$).
In particular the distribution does not depend on $\phi$.
\end{lemma}
\begin{proof}
The real Hadamard test outputs $0$ with probability $\frac12(1+\mathrm{Re}\bra{\Omega}P_\delta\ket\Omega)$, which equals $\frac12(1+\E_{\omega\sim p^\Omega}\cos2\pi\langle\omega,\delta\rangle)$ by \eqref{eq:kernel}; the imaginary variant is analogous.
\end{proof}

\begin{definition}[QFF training]\label{def:qff}
A \emph{phase-oblivious QFF trainer} for a density $p$ is a QPT algorithm $\Train_p$ that has sample access to $\cD$ and to copies of $\ket{\Omega_{p,\phi}}$, uses the copies only in Hadamard tests (with adaptively chosen $\delta$), and outputs a classical description $C$.
The resulting classifier is $h=(C,\ket{\Omega_{p,\phi}})$, shipped with as many copies as requested.
The phases are $\phi=F_k$ for a fresh key $k$ of a qPRF $F:\Omega\to\mathbb Z_q$ with $q=2^\lambda$; the key is then discarded.
\end{definition}

For example, $\Train_p$ may estimate the kernel matrix $K_{ij}=\mathrm{Re}\,\kappa_{p^\Omega}(x_i-x_j)$ on training points by Hadamard tests and fit a kernel machine, with decision value $f(x)=\sum_j\alpha_j\mathrm{Re}\,\kappa_{p^\Omega}(x-x_j)$.
By Bochner's theorem this is an exact, infinite-feature form of random Fourier features~\cite{RR07}.
When $p=\rho$ the kernel is Gaussian and classically easy, and the QFF model is a toy model: it isolates the effect of quantum delivery on a backdoor whose classical security is understood.

\begin{lemma}[Efficient preparation]\label{lem:prep}
Let $n\log_2N\le\poly(\lambda)$, $1/\beta\le\poly(\lambda)$, $\gamma\le\poly(\lambda)$ and $L\le2^{\poly(\lambda)}$. For $p=\rho$ and for the root-pancake density $p=\tilde p_w$ of \cref{sec:pancake-backdoor} (given $w$), the canonical point-value state $\ket{\Omega_{p,0}}$ and the canonical cell-mass state, with amplitudes $\sqrt{p^{\mathrm c}}$ of \cref{sec:dlp}, can be prepared to trace distance $2^{-\lambda}$ in time $\poly(\lambda)$; for point values we assume that the grid captures half of the mass, $\sum_\omega\varepsilon^np(\omega)\ge\frac12$, which holds under the conditions of \cref{cor:pancake-undetectable} (proof of \cref{prop:gridsamples}) and of \cref{thm:griddetect} (\cref{prop:tau}). Given efficient coherent access to $\phi$, the same holds with phases $\phi$.
\end{lemma}
\begin{proof}
Order the $n\log_2N$ qubits by coordinate and then by bit, and let a \emph{node} be a prefix of these bits; it determines an axis-aligned box. The Grover--Rudolph procedure~\cite{GR02} rotates the next qubit, controlled on the node $v$, by the angle with $\cos^2\theta_v=x_v:=M_{v0}/M_v$, where $M_v$ is the normalized mass of the box. With estimates $\hat x_v\in[0,1]$ it prepares exactly the amplitudes $\sqrt{\hat p}$ of the distribution $\hat p$ with these conditionals. Writing $p$ and $\hat p$ as products of conditionals and changing one level at a time, $\mathrm{TV}(p,\hat p)\le\sum_vM_v|x_v-\hat x_v|$. If every box mass is computed to absolute error $\eta$, then $M_v|x_v-\hat x_v|\le2\eta$ (and $\hat x_v$ is arbitrary when $\hat M_v=0$), which gives $\mathrm{TV}\le4N^n\eta$, and the two states are within trace distance $\sqrt{2\,\mathrm{TV}}$. It therefore suffices to compute every box mass, coherently on the node, to absolute error $\eta=2^{-n\log_2N-2\lambda-3}$, that is, with $\poly(\lambda)$ bits.

Every unnormalized box mass is a finite sum of products over coordinates. For $\rho$ there is one product. For $\tilde p_w$, Poisson summation gives $b(s)^2=2\beta^2\sum_ld_le^{2\pi il\gamma s}$ with $0<d_l=\sum_jc_jc_{l-j}\le(1+\frac1{2\beta})e^{-\pi\beta^2l^2}$, hence
\[
\rho(y)b(\langle y,w\rangle)^2=2\beta^2\sum_ld_l\prod_{i=1}^n\rho(y_i)e^{2\pi il\gamma w_iy_i},
\]
and truncating to $|l|\le\ell_0=O(\sqrt{n\log N+\lambda}/\beta)$ changes every normalized mass by less than $\eta/2$. Each factor is therefore a one-dimensional quantity for $f(t)=\rho(t)e^{2\pi i\theta t}$ with $|\theta|\le\ell_0\gamma$.
For cell masses it is $\int_a^bf$ over an interval, which is computed with the complex error function to any polynomial number of bits.
For point values it is $S=\sum_{m=a}^{b}f(\varepsilon(m+\frac12))$. Let $\theta_{\max}=\ell_0\gamma$ and $k=\lceil83\theta_{\max}^2\rceil+2n\log_2N+3\lambda$, both polynomial. Since $|S|\le\varepsilon^{-1}+1$ for every factor and, by the assumption on the grid and $\tilde Z\ge\beta$, the unnormalized grid total is at least $\beta\varepsilon^{-n}/2$, an absolute error $2^{-k}\varepsilon^{-1}$ in every factor changes each normalized mass by at most $\poly(\lambda)\,2^{2n-k}/\beta<\eta/2$ for large $\lambda$.
If $\varepsilon\ge\varepsilon_0:=\pi/(2e^{\pi}\sqrt k)$, the terms with $|\varepsilon(m+\frac12)|>\sqrt k$ contribute at most $(2/\varepsilon+2)e^{-\pi k}\le2^{-k}\varepsilon^{-1}$, and the remaining at most $2\sqrt k/\varepsilon_0+1=\poly(\lambda)$ terms are summed directly.
If $\varepsilon<\varepsilon_0$, the Euler--Maclaurin formula of order $k$ expresses $S$ as $\varepsilon^{-1}\int f$ over the interval plus endpoint terms $\varepsilon^{2j-1}f^{(2j-1)}$, $j\le k$, which are Hermite polynomials times $f$; the remainder is at most $2\zeta(2k)(2\pi)^{-2k}\varepsilon^{2k-1}\int_\R|f^{(2k)}|$. Cauchy's estimate on circles of radius $\sqrt k$ gives $\int_\R|f^{(2k)}|\le2(4e^{2\pi}k)^ke^{2\pi|\theta|\sqrt k}$, hence the remainder is at most $8\varepsilon^{-1}(e^{2\pi}k\varepsilon^2/\pi^2)^ke^{2\pi|\theta|\sqrt k}$. Here $e^{2\pi}k\varepsilon^2/\pi^2\le\frac14$ by $\varepsilon<\varepsilon_0$, and $e^{2\pi|\theta|\sqrt k}\le2^k$ by $k\ge83\theta_{\max}^2$. The remainder is therefore at most $8\varepsilon^{-1}2^{-k}$, which suffices after replacing $k$ by $k+3$.
All operations are uniform classical arithmetic on $\poly(\lambda)$-bit numbers and run reversibly on the node register. The phases are added by computing $\phi(\omega)$ into a register, applying $\ket a\mapsto e^{2\pi ia/q}\ket a$, and uncomputing.
\end{proof}

\label{sec:pancake-backdoor}

The honest trainer uses $p=\rho$.
The backdoored trainer uses, with a uniformly random unit vector $w$ as the backdoor key, the \emph{root-pancake} density
\[
\begin{gathered}\tilde p_w(y)=\tilde Z^{-1}\rho(y)\,b(\langle y,w\rangle)^2,\\ b(s)=\sum_{k\in\mathbb Z}\rho_{\sqrt2\beta}(\gamma s-k),\end{gathered}
\]
and is otherwise identical.
Its square root is a sum of Gaussians with an explicit Fourier transform, and it is negligibly close to the Gaussian pancakes of \cref{def:pancakes}: $\mathrm{TV}(\tilde p_w,p_w)\le6\beta^{-1/2}e^{-\pi/(8\beta^2)}$ (\cref{lem:rootpancake}).

A QPT construction cannot hold an exactly uniform real $w$. It uses a $b$-bit approximation $\hat w$, obtained by rounding each coordinate of $w$ to $b$ bits, coupled with $w$ in such a way that $\|w-\hat w\|\le\sqrt n\,2^{-b}$; a QPT sampler achieves this coupling up to probability $2^{-\lambda}$ by sampling a standard Gaussian vector to $b+\lceil\log_2n\rceil+\lambda$ bits, normalizing and rounding. All amplitudes, the activation and the effectiveness bounds below are computed with $\hat w$, for which $\tilde p_{\hat w}$ is the root-pancake density with unit direction $\hat w/\|\hat w\|$ and spacing $\gamma\|\hat w\|=\gamma(1\pm\sqrt n2^{-b})$. The ideal $w$ enters only through the hardness assumption, and the next lemma connects the two experiments.

\begin{lemma}[Finite-precision key]\label{lem:keyprecision}
Let $\beta\le\frac12$, write $\tilde\psi_v$ for the normalized amplitude $\sqrt{\tilde p_v}$ of the continuum root-pancake state for a vector $v$, and $\ket{u_v}$ for the normalized point-value grid state, on a grid with $n\varepsilon\le1$ capturing half of the mass. Then
\[
\begin{gathered}\|\tilde\psi_w-\tilde\psi_{\hat w}\|_2\le4\gamma\beta^{-3/2}\|w-\hat w\|,\\ \big\|\ket{u_w}-\ket{u_{\hat w}}\big\|\le10\,\gamma\sqrt n\,L\,\beta^{-3/2}\|w-\hat w\|,\end{gathered}
\]
and the cell-mass states obey the first bound up to the negligible effect of box conditioning. Consequently, if $T+t=\poly(\lambda)$ copies and samples are used and $b\ge\lambda+\log_2\big(10(T+t)\gamma nL\beta^{-3/2}\big)$, which is $\poly(\lambda)$ when $\log L\le\poly(\lambda)$, the experiments with $w$ and with $\hat w$ are within total variation (trace distance) $O(2^{-\lambda})$.
\end{lemma}
\begin{proof}
Write $b(s)=\sum_k\rho_\sigma(\gamma s-k)$ with $\sigma=\sqrt2\beta$. The function $|\rho_\sigma'|$ is unimodal on each half-line, with $\int|\rho_\sigma'|=2$ and $\max|\rho_\sigma'|=\sqrt{2\pi/e}/\sigma$, hence $\sum_k|\rho_\sigma'(t-k)|\le2+2\sqrt{2\pi/e}/\sigma\le(1+2\sqrt{\pi/e})/\beta\le4/\beta$ for $\beta\le\frac12$, and $\sup_s|b'(s)|\le4\gamma/\beta$. The unnormalized amplitudes $\rho_{\sqrt2}(y)b(\langle y,v\rangle)$ therefore satisfy $|b(\langle y,w\rangle)-b(\langle y,\hat w\rangle)|\le(4\gamma/\beta)|\langle y,w-\hat w\rangle|$, and $\int\rho(y)\langle y,v\rangle^2dy=\|v\|^2/(2\pi)$ gives an $L^2$ distance at most $4\gamma\beta^{-1}(2\pi)^{-1/2}\|w-\hat w\|$. Both norms are $\tilde Z^{1/2}\ge\beta^{1/2}$ by \cref{lem:rootpancake}, and $\|u/\|u\|-v/\|v\|\|\le2\|u-v\|/\|u\|$ gives the first bound. On the grid, $|\langle\omega,w-\hat w\rangle|\le\frac12\sqrt nL\|w-\hat w\|$ on the box, $\sum_\omega\varepsilon^n\rho(\omega)\le e^{n\varepsilon}\le3$, and the unnormalized norm is at least $(\tilde Z/2)^{1/2}\ge(\beta/2)^{1/2}$; the same steps give the factor $4\sqrt6<10$. Cell-mass amplitudes are square roots of box-conditioned cell probabilities, and coarse-graining does not increase the Hellinger distance, $\|\sqrt{P^{\mathrm c}_w}-\sqrt{P^{\mathrm c}_{\hat w}}\|\le\|\tilde\psi_w-\tilde\psi_{\hat w}\|_2$. Finally, pure states at distance $d$ are within trace distance $d$, their sample distributions within total variation $2d$, and a hybrid over the $T+t$ uses, with $\|w-\hat w\|\le\sqrt n2^{-b}$, gives the last claim.
\end{proof}

In the continuum the kernel of $p_w$ has a closed form.

\begin{proposition}\label{prop:pancake-kernel}
For all $\beta,\gamma>0$, $\kappa_{p_w}(\delta)=\frac{\beta}{Z}\sum_{j\in\mathbb Z}e^{-\pi\beta^2j^2}\rho(\delta+j\gamma w)$.
Consequently, if $\gamma\ge1$, then for $\|\delta\|\le R$,
\[
\big|\kappa_{p_w}(\delta+\gamma w)-\kappa_{p_w}(\delta)\big|\le7\beta^2\big(2R/\gamma+3\big),
\]
whereas the honest kernel satisfies $\kappa_\rho(\delta+\gamma w)\le e^{-\pi\max\{\gamma-R,0\}^2}$.
\end{proposition}
\begin{proof}
By \cref{lem:pancake-facts},
\[
\begin{aligned}\kappa_{p_w}(\delta)&=\tfrac1Z\textstyle\int\rho(y)g(\langle y,w\rangle)e^{2\pi i\langle y,\delta\rangle}dy\\&=\tfrac\beta Z\textstyle\sum_je^{-\pi\beta^2j^2}\int\rho(y)e^{2\pi i\langle y,\delta+j\gamma w\rangle}dy,\end{aligned}
\]
and $\hat\rho=\rho$.
Reindexing, $\kappa_{p_w}(\delta+\gamma w)-\kappa_{p_w}(\delta)=\frac\beta Z\sum_j\big(e^{-\pi\beta^2(j-1)^2}-e^{-\pi\beta^2j^2}\big)\rho(\delta+j\gamma w)$.
Each coefficient is at most $\pi\beta^2|2j-1|$ in absolute value, and $\rho(\delta+j\gamma w)\le\rho(t+j\gamma)$ with $t=\langle\delta,w\rangle$, $|t|\le R$.
For $|j|\le R/\gamma+1$ we have $|2j-1|\le2R/\gamma+3$, and $\sum_j\rho(t+j\gamma)\le1.91$ for $\gamma\ge1$.
For $|j|=\lceil R/\gamma\rceil+1+m$ with $m\ge0$ we have $|t+j\gamma|\ge(m+1)\gamma$, and these terms contribute at most $2\sum_{m\ge0}(2R/\gamma+2m+5)e^{-\pi(m+1)^2\gamma^2}\le0.087\,(2R/\gamma+5)+10^{-5}$.
Since $2R/\gamma+3\ge3$, altogether $\sum_j|2j-1|\rho(t+j\gamma)\le2.1\,(2R/\gamma+3)$, and $2.1\pi<7$.
Finally $\beta/Z\le1$ by \cref{lem:pancake-facts}.
\end{proof}

If training points and inputs lie in a ball of radius $R_0$, the continuum decision value for $p_w$ satisfies $|\tilde f(x+\gamma w)-\tilde f(x)|\le7\|\alpha\|_1\beta^2(4R_0/\gamma+3)$. This is an approximate invariance of the score in the sense of Bogdanov, Rosen and Vafa~\cite{BRV26}; the sign need not be preserved near a decision boundary.
We write $\mathsf E_{\mathrm{inv}}$ for this quantitative invariance predicate, with the displayed tolerance and $\Activate(x,w)=x+\gamma w$.
Replacing $p_w$ by $\tilde p_w$ adds at most $24\|\alpha\|_1\beta^{-1/2}e^{-\pi/(8\beta^2)}$ to the score-change bound by \cref{lem:rootpancake}, once for each of the two kernel evaluations.
The white-box RFF backdoor of Goldwasser et al.~\cite{GKVZ22} uses non-homogeneous CLWE samples as frequencies and phases and gives label flips. Our lifting theorem below extends to a quantum delivery of that construction only once its premises are verified for a specified encoding of the joint frequencies and offsets: efficient canonical preparation, negligible collision probability, phase-oblivious training, and survival of the label flips under the quantum evaluator. Classical sample hardness alone does not give these premises; for instance, a uniform superposition over $m=\poly(\lambda)$ sampled features has collision probability at least $1/m$. We do not carry out this verification.

\subsection{Random phases: copies are no better than samples}\label{sec:randomphase}

\begin{lemma}[Phase twirl]\label{lem:twirl}
Let $p$ be a distribution on a finite set $\Omega$, $q>t$, and $\phi$ uniform in $\mathbb Z_q^\Omega$.
Let $\rho_t=\E_\phi\big[\big(\ketbra{\Omega_{p,\phi}}{\Omega_{p,\phi}}\big)^{\otimes t}\big]$.
Let $\sigma_t$ be the state produced by sampling $\omega_1,\dots,\omega_t\sim p$ independently and preparing $\ket{\mathrm{sym}_M}$ for $M=\{\omega_1,\dots,\omega_t\}$ if the samples are distinct, and $\ket{\omega_1,\dots,\omega_t}$ otherwise.
Then $\mathrm{TD}(\rho_t,\sigma_t)\le\Pr[\exists k<l:\omega_k=\omega_l]\le\binom t2\sum_\omega p(\omega)^2$.
\end{lemma}
\begin{proof}
Expanding the tensor power, the coefficient of $\ket{\vec\omega}\bra{\vec\omega'}$ in $\rho_t$ is
\[
\prod_k\sqrt{p(\omega_k)p(\omega'_k)}\;\E_\phi\Big[e^{2\pi i\sum_\omega c_\omega\phi(\omega)/q}\Big],
\]
where $c_\omega$ is the number of occurrences of $\omega$ in $\vec\omega$ minus that in $\vec\omega'$.
The values $\phi(\omega)$ are independent and uniform, and the expectation factorizes as $\prod_\omega\E[e^{2\pi ic_\omega\phi(\omega)/q}]$, which is $1$ if every $c_\omega\equiv0\pmod q$ and $0$ otherwise.
Since $|c_\omega|\le t<q$, this happens exactly when $\vec\omega$ and $\vec\omega'$ are orderings of the same multiset.
Hence $\rho_t$ is block diagonal with respect to the decomposition of $(\mathbb C^{\Omega})^{\otimes t}$ into the span $\mathcal H_{\mathrm{dist}}$ of tuples with distinct entries and its complement $\mathcal H_{\mathrm{coll}}$.
On $\mathcal H_{\mathrm{dist}}$, the block of a $t$-set $M$ is $t!\prod_{\omega\in M}p(\omega)\ketbra{\mathrm{sym}_M}{\mathrm{sym}_M}$, and $t!\prod_{\omega\in M}p(\omega)$ is the probability that $t$ samples are distinct and form $M$; this agrees with $\sigma_t$.
On $\mathcal H_{\mathrm{coll}}$ both states are positive semidefinite with trace equal to the collision probability $P_{\mathrm{coll}}$.
Therefore $\|\rho_t-\sigma_t\|_1\le2P_{\mathrm{coll}}$, and $P_{\mathrm{coll}}\le\binom t2\sum_\omega p(\omega)^2$ by a union bound.
\end{proof}

By \cref{lem:sym}, $\sigma_t$ can be prepared efficiently from the $t$ samples.

\begin{theorem}[Lifting classical white-box undetectability]\label{thm:lift}
Let $p,p'$ be densities such that (a) $\ket{\Omega_{p,0}}$ and $\ket{\Omega_{p',0}}$ are efficiently preparable, (b) $\sum_\omega p^\Omega(\omega)^2$ and $\sum_\omega p'^\Omega(\omega)^2$ are negligible, and (c) no QPT algorithm distinguishes $\poly(\lambda)$ samples of $p^\Omega$ from $\poly(\lambda)$ samples of $p'^\Omega$ with non-negligible advantage.
Let $\Train_p$ be a phase-oblivious QFF trainer and let $\Backdoor$ run $\Train_{p'}$ with the same code.
Then the backdoor is A4-undetectable.
\end{theorem}
\begin{proof}
Fix a QPT auditor that receives $C$ and $t$ copies.
Let $T$ be the number of copies used by training.
Consider the hybrids, for the honest density $p$:
\begin{itemize}[leftmargin=*]
  \item[$H_0$:] the real experiment, with $\phi=F_k$.
  \item[$H_1$:] $\phi$ is a uniformly random function $\Omega\to\mathbb Z_q$. The whole experiment, including the auditor, is a QPT algorithm that prepares the $T+t$ copies using two superposition queries to $\phi$ each (\cref{lem:prep}), hence $H_0\approx H_1$ by qPRF security.
  \item[$H_2$:] training is run on simulated Hadamard-test outcomes generated from $T$ independent samples of $p^\Omega$ as in \cref{lem:hadamard}, and the auditor receives $C$ together with the state $\rho_t$.
  Conditioned on $\phi$, the $T+t$ copies are independent identical pure states.
  Training touches only the first $T$, and by \cref{lem:hadamard} the conditional distribution of each test outcome, given the previous ones, does not depend on $\phi$.
  The transcript, and with it $C$, is therefore independent of $(\phi,\text{remaining copies})$ and has the same distribution as with simulated outcomes.
  Averaging over $\phi$, the auditor's view is $C\otimes\rho_t$, exactly as in $H_2$.
  \item[$H_3$:] $\rho_t$ is replaced by $\sigma_t$. By \cref{lem:twirl} and (b) this changes the view by a negligible trace distance.
\end{itemize}
In $H_3$ the auditor's view is computed efficiently from $T+t$ samples of $p^\Omega$ and from samples of $\cD$.
The same hybrids apply to $p'$.
An auditor that distinguishes the honest and backdoored real experiments with non-negligible advantage therefore distinguishes $T+t$ samples of $p^\Omega$ from $T+t$ samples of $p'^\Omega$, contradicting (c).
\end{proof}

\begin{corollary}\label{cor:pancake-undetectable}
Let $\gamma\ge2\sqrt n$, $1/\poly(n)\le\beta\le1/\log\lambda$ with $\gamma/\beta\le\poly(n)$ and $\lambda\le n\le\poly(\lambda)$, and let $\varepsilon\le\nu\beta/(34n\gamma)$ and $L\ge\sqrt{(4/\pi)\ln(16n/(\beta\nu))}$ for a negligible $\nu=\nu(\lambda)\ge2^{-\poly(\lambda)}$, with $N=L/\varepsilon$ a power of two and $\log_2N\le\poly(\lambda)$. These conditions imply those of \cref{lem:prep}, and the total output register of $t=\poly(\lambda)$ copies has $tn\log_2N=\poly(\lambda)$ qubits.
Assume a secure qPRF. Under \cref{ass:clwe}, the randomized delivery of \cref{sec:pancake-backdoor} is A4-undetectable.
\end{corollary}
\begin{proof}
Condition (a) is \cref{lem:prep}.
For (b), $\sup\tilde p_w\le1.02/\beta$ by \cref{lem:rootpancake}, and the grid normalization $\sum_\omega\varepsilon^n\tilde p_w(\omega)$ is at least $1/2$ by the proof of \cref{prop:gridsamples}, which gives $\sum_\omega p^\Omega(\omega)^2\le\max_\omega p^\Omega(\omega)\le2.04\,\varepsilon^n/\beta\le2^{-n}=\negl$; the Gaussian case is similar.
For (c), by \cref{prop:gridsamples} each grid sample is within total variation $\nu$ of a rounded, box-conditioned sample of $\tilde p_w$ (respectively $\rho$), and by \cref{lem:rootpancake} $\tilde p_w$ is within total variation $6\beta^{-1/2}e^{-\pi/(8\beta^2)}=\negl$ of $p_w$ when $\beta\le1/\log\lambda$. Rounding and conditioning on the box are efficient, and $\poly(\lambda)$ grid samples are simulable, up to negligible statistical distance, from $\poly(\lambda)$ samples of $H_{w,\beta,\gamma}$ (respectively $\cD_{\R^n}$), and a distinguisher for the grid distributions contradicts \cref{ass:clwe}.
\end{proof}

The tolerance of $\mathsf E_{\mathrm{inv}}$ was derived for continuum kernels, while the delivered classifier uses the point-value grid distribution $P_{\mathrm{pt}}$. The next statement transfers it to the same implemented object.

\begin{proposition}[Finite-grid effectiveness]\label{prop:gridinv}
Let $P_{\mathrm{pt}}$ and $P_{\mathrm{cell}}$ be as in \cref{prop:gridsamples} with $\mathrm{TV}(P_{\mathrm{pt}},P_{\mathrm{cell}})\le\nu$, and let $a_B$ be the mass of $\tilde p_w$ outside the box. Then for all $u\in\R^n$,
\[
|\kappa_{P_{\mathrm{pt}}}(u)-\kappa_{\tilde p_w}(u)|\le2\nu+2a_B+\pi\varepsilon\sqrt n\,\|u\|.
\]
Consequently, if the training points and inputs satisfy $\|x\|,\|x_j\|\le R_0$ and $x+\gamma w$ is a legal input, the grid decision value $f(x)=\sum_j\alpha_j\mathrm{Re}\,\kappa_{P_{\mathrm{pt}}}(x-x_j)$ satisfies
\[
\begin{aligned}&|f(x+\gamma w)-f(x)|/\|\alpha\|_1\\&\quad\le7\beta^2\big(\tfrac{4R_0}\gamma+3\big)+24\beta^{-1/2}e^{-\pi/(8\beta^2)}\\&\quad+4\nu+4a_B+\pi\varepsilon\sqrt n\,(4R_0+\gamma).\end{aligned}
\]
Under the conditions of \cref{cor:pancake-undetectable}, $a_B\le\nu/4$ and the last line is at most $\nu(6+R_0/\gamma)$, which is negligible for $R_0\le\poly(\lambda)$.
\end{proposition}
\begin{proof}
Changing a distribution by total variation $\nu$ changes the expectation of a function of modulus at most one by at most $2\nu$, and conditioning on the box changes it by at most $2a_B$. A cell center $r(y)$ satisfies $\|r(y)-y\|\le\varepsilon\sqrt n/2$, which gives $|e^{2\pi i\langle r(y),u\rangle}-e^{2\pi i\langle y,u\rangle}|\le\pi\varepsilon\sqrt n\|u\|$. For the score, apply this at $u=x-x_j$ and $u=x-x_j+\gamma w$, of norms at most $2R_0$ and $2R_0+\gamma$, and add the continuum bound of \cref{prop:pancake-kernel} with the root-pancake allowance. Under the conditions of \cref{cor:pancake-undetectable}, the proof of \cref{prop:gridsamples} gives $a_B\le1-T\le\nu/4$, and $\varepsilon\le\nu\beta/(34n\gamma)$ with $\beta\le\frac12$ gives $\pi\varepsilon\sqrt n(4R_0+\gamma)\le0.05\,\nu(4R_0/\gamma+1)$.
\end{proof}
The predicate $\mathsf E_{\mathrm{inv}}$ for the delivered model uses this enlarged tolerance, with activation $x\mapsto x+\gamma\hat w$ and the input domain closed under it.

\subsection{Canonical phases: the quantum Fourier transform exposes the backdoor}\label{sec:construction}

Suppose instead that the model specification fixes the phases, $\phi\equiv0$, as a canonical encoding would.
Then the auditor can apply a quantum Fourier transform to a copy of the frequency state.
We first analyze this in the CV idealization of \cref{sec:cv}, where the transform is a homodyne measurement and the analysis is exact, and then transfer it to the qubit grid.

In the CV model the honest frequency state is $\psi_{\mathrm G}(y)=\rho_{\sqrt2}(y)$, a Gaussian state with $|\psi_{\mathrm G}|^2=\rho$, and the backdoored state is $\psi_w=\sqrt{p_w}$.
Writing $y=sw+y_\perp$,
\[
\psi_w(y)=\rho_{\sqrt2}(y_\perp)Z^{-1/2}a(s),\ \ a(s)=\rho_{\sqrt2}(s)\sqrt{g_{\beta,\gamma}(s)}.
\]
Thus $\psi_w$ is obtained from a one-mode finite-energy GKP-type grid state $a/\sqrt Z$ (spacing $1/\gamma$, peak width about $\beta/\gamma$) and $n-1$ Gaussian modes by the passive linear-optical network that rotates $e_1$ to $w$.
The backdoor key is hidden in which direction of an $n$-mode Gaussian state carries a grid.

\begin{theorem}[Detection]\label{thm:detect}
Let $\gamma\ge2\sqrt n$ and $\beta\le1/2$.
Let the auditor measure all momentum quadratures of one copy, obtaining $\xi\in\R^n$, and output ``backdoored'' iff $\|\xi\|\ge\gamma/2$.
Then
\[
\begin{aligned}&\Pr_{\psi_{\mathrm G}}[\text{backdoored}]\le e^{-5n},\\
&\Pr_{\psi_w}[\text{honest}]\le\Big(\sqrt{2\beta}+8\sqrt{\beta\gamma}\,e^{-\pi\gamma^2/2}\\&\hphantom{\Pr_{\psi_w}[\text{honest}]\le\Big(}+3\beta^{-1/2}e^{-\pi/(8\beta^2)}\Big)^2 .\end{aligned}
\]
For the root-pancake state $\tilde\psi_w$ of \cref{sec:pancake-backdoor} the same bounds hold without the last term (\cref{lem:rootpancake}(ii)).
The leading term in the upper bound on the miss probability is $2\beta$ when its two error terms are small relative to $\sqrt\beta$. With $t$ independent copies the test ``some outcome has $\|\xi\|\ge\gamma/2$'' errs with probability at most $te^{-5n}$ on honest states and at most $(2.01\beta)^t$ on backdoored ones for $\beta\le0.1$ and $n\ge4$.
\end{theorem}

\begin{proof}
\emph{Honest state.} $\widehat{\rho_{\sqrt2}}=2^{n/2}\rho_{1/\sqrt2}$, and the outcome density is $2^n\rho_{1/2}(\xi)$: the coordinates of $\xi$ are independent Gaussians of variance $\sigma^2=1/(8\pi)$.
Then $\|\xi\|^2/\sigma^2\sim\chi^2_n$, and the threshold is $(\gamma/2)^2/\sigma^2\ge8\pi n>(11+2\sqrt5)n=n+2\sqrt{n\cdot5n}+2\cdot5n$, hence \cref{lem:chi2} with $x=5n$ gives the bound.

\emph{Backdoored state.} The outcome density factorizes: $\xi_\perp$ is distributed as in the honest case, independently of $\xi_w=\langle\xi,w\rangle$, whose density is $|\widehat{a}(\xi_w)|^2/Z$.
Since $\|\xi\|\ge|\xi_w|$, it suffices to bound $P:=\Pr[|\xi_w|<\gamma/2]=\|\mathbb 1_I\hat a\|^2/Z$ with $I=(-\gamma/2,\gamma/2)$.

Let $b(s)=\sum_k\rho_{\sqrt2\beta}(\gamma s-k)$.
For every $s$, let $k_0$ be the integer nearest to $\gamma s$; then $\sqrt{g(s)}\ge\sqrt{\rho_\beta(\gamma s-k_0)}=\rho_{\sqrt2\beta}(\gamma s-k_0)$ and $\sqrt{g(s)}\le b(s)$, hence
\[
\begin{aligned}0\le b(s)-\sqrt{g(s)}&\le\sum_{k\ne k_0}\rho_{\sqrt2\beta}(\gamma s-k)\\&\le2\sum_{m\ge0}e^{-\pi(m+1/2)^2/(2\beta^2)}\\&\le3e^{-\pi/(8\beta^2)}=:\eta_\beta .\end{aligned}
\]
Let $\tilde a=\rho_{\sqrt2}b$. Then $\|a-\tilde a\|_2\le\eta_\beta\|\rho_{\sqrt2}\|_2=\eta_\beta$, and by Plancherel $\|\hat a-\hat{\tilde a}\|_2\le\eta_\beta$.
By Poisson summation $b(s)=\sqrt2\beta\sum_je^{-2\pi\beta^2j^2}e^{2\pi ij\gamma s}$, hence
\[
\hat{\tilde a}(t)=2\beta\sum_{j\in\mathbb Z}e^{-2\pi\beta^2j^2}\rho_{1/\sqrt2}(t-j\gamma).
\]
The $j=0$ term $T_0=2\beta\rho_{1/\sqrt2}$ has $\|T_0\|_2^2=4\beta^2\int e^{-4\pi t^2}dt=2\beta^2$.
For $t\in I$ and $j\ne0$, $|t-j\gamma|\ge(|j|-\tfrac12)\gamma$, and the remaining terms are at most $2\beta\cdot2\sum_{m\ge1}e^{-2\pi\gamma^2(m-1/2)^2}\le6\beta e^{-\pi\gamma^2/2}$ pointwise on $I$, and their $L^2(I)$ norm is at most $6\beta\sqrt\gamma e^{-\pi\gamma^2/2}$.
Therefore
\[
\sqrt{P}=\frac{\|\mathbb 1_I\hat a\|}{\sqrt Z}\le\frac{\sqrt2\beta+6\beta\sqrt\gamma e^{-\pi\gamma^2/2}+\eta_\beta}{\sqrt Z},
\]
and $Z\ge\beta$ (\cref{lem:pancake-facts}) gives the claim, with $6\le8$.
For independent copies the honest error follows by a union bound. Dividing the backdoored bracket by $\sqrt\beta$ gives $\sqrt2+8\sqrt\gamma\,e^{-\pi\gamma^2/2}+3\beta^{-1}e^{-\pi/(8\beta^2)}$. The corrections are maximized at $\gamma=4$ and $\beta=0.1$ in the stated range, and their sum is below $10^{-8}$; raising the single-copy miss bound to the $t$th power gives the claim.
\end{proof}

\begin{proposition}[Direction of a flagged outcome]\label{prop:key}
For the backdoored continuum state of \cref{thm:detect}, let $F=\{\|\xi\|\ge\gamma/2\}$ and let $\theta$ be the acute angle between $\xi$ and the line spanned by $w$. Then $\Pr[F\ \text{and}\ \theta>27^\circ]\le e^{-n}$. If $\Pr[F]>0$, the corresponding conditional error is at most $\min\{1,e^{-n}/\Pr[F]\}$.
\end{proposition}
\begin{proof}
For $n=1$ the angle is zero. Otherwise $\|\xi_\perp\|^2/\sigma^2\sim\chi^2_{n-1}$, and by \cref{lem:chi2} with $x=n$, $\|\xi_\perp\|^2\le5n\sigma^2$ except on an event of probability $e^{-n}$ or less. On this good event and $F$, $\sin\theta=\|\xi_\perp\|/\|\xi\|\le\sqrt{5/(8\pi)}<\sin 27^\circ$. Thus the joint bad event has probability at most $e^{-n}$; dividing by $\Pr[F]$ gives the conditional statement. Independence of the flag and the angle is not assumed.
\end{proof}
The typical angle is much smaller: a flagged outcome usually has $|\xi_w|\approx|j|\gamma\ge\gamma$ and $\|\xi_\perp\|\approx\sqrt{n/(8\pi)}\approx0.1\gamma$, giving about $6^\circ$.
Averaging the outer products $\xi\xi^\top$ of flagged outcomes over $t$ copies and taking the top eigenvector reduces the error further (\cref{sec:numerics}).

The grid model of \cref{sec:qff} replaces the CV register by $n\log_2N$ qubits and the homodyne measurement by the quantum Fourier transform over $\mathbb Z_N^n$ (centered), whose outcome $m$ is read as the frequency $\xi_m=m/L$.
The next lemma, proved in \cref{sec:gridproofs}, bounds the effect of this replacement for states to which shifted-lattice Poisson summation applies, including the two profiles used in the grid theorem.

\begin{lemma}[Discretization]\label{lem:discretize}
Let $\psi\in L^2(\R^n)$ be continuous with $\|\psi\|=1$, and let $\varphi=\hat\psi$ be continuous. Assume the shifted-lattice Poisson identity used below holds with absolutely converging sums (for instance, $\psi$ Schwartz). Take $v\ne0$.
Let $K=\{-N/2,\dots,N/2-1\}^n$, let $v\in\mathbb C^K$ be any vector, and let $\mu_{\mathrm d}$ be the distribution of $\xi_m$ when $m$ is drawn with probability $|(F_Nv)_m|^2/\|v\|^2$, $F_N$ the centered DFT.
Let $\mu_{\mathrm c}$ have density $|\varphi|^2$. Define
\begin{align*}
\tau_0&=\big\|v-(\varepsilon^{n/2}\psi(\omega_k))_{k\in K}\big\|,\\
\tau_1&=\sum_{b\in\mathbb Z^n\setminus\{0\}}\big\|(\varepsilon^{n/2}\psi(\omega_{k+bN}))_{k\in K}\big\|,\\
\tau_2&=\Big(\sum_{m\in K}L^{-n}\Big(\sum_{a\in\mathbb Z^n\setminus\{0\}}|\varphi(\xi_m+a/\varepsilon)|\Big)^2\Big)^{1/2},\\
\tau_3&=\Big(\sum_{m\in K}\int_{D_m}|\varphi(\xi)-\varphi(\xi_m)|^2d\xi\\&\qquad+\int_{\R^n\setminus\cup_mD_m}|\varphi|^2\Big)^{1/2},
\end{align*}
with $\omega_k=\varepsilon(k+\frac12\mathbf 1)$ for $k\in\mathbb Z^n$ and $D_m=\xi_m+[-\frac1{2L},\frac1{2L})^n$.
Then, with $\tau:=\tau_0+\tau_1+\tau_2+\tau_3$, for every union $E$ of cells $D_m$,
$|\mu_{\mathrm d}(E)-\mu_{\mathrm c}(E)|\le4\tau$.
\end{lemma}

With canonical phases the grid frequency states have amplitudes proportional to $\psi(\omega)$ for $\psi=\rho_{\sqrt2}$ (honest) and $\psi=\tilde\psi_w=\sqrt{\tilde p_w}$ (backdoored), which gives $\tau_0=0$.
\cref{sec:gridproofs} bounds $\tau_1,\tau_2,\tau_3$ explicitly (\cref{prop:tau}) and proves the following.

\begin{theorem}[Detection on the qubit grid]\label{thm:griddetect}
Let $n\ge1$, $\beta\le1/2$, $\gamma\ge2\sqrt n$, $\delta\in(0,1)$, $\kappa=\sqrt{(32/\pi)(n+\ln(10^4/(\beta\delta^2)))}$, and
\[
\begin{gathered}\varepsilon\le\min\Big\{\frac12,\frac{\beta}{\gamma\kappa}\Big\},\\ L\ge\max\Big\{\frac{305\,n}{\sqrt\beta\,\delta},\ 2.26\sqrt{1.43n+\ln\frac{40}{\sqrt\beta\,\delta}}\Big\}.\end{gathered}
\]
Apply the QFT to one copy of the canonical-phase grid frequency state and flag it iff the outcome satisfies $\|\xi_m\|\ge\gamma/2$.
Then honest states are flagged with probability at most $e^{-5n}+\delta$, and root-pancake states are missed with probability at most $\big(\sqrt{2\beta}+5\sqrt{\beta\gamma}\,e^{-\pi\gamma^2/3}\big)^2+\delta$.
There is also an admissible grid with $\log_2(L/\varepsilon)=O(\log(n\gamma/(\beta\delta)))$ qubits per coordinate: take $L$ equal to the displayed lower bound and $\varepsilon=L/N$, where $N$ is the least power of two with $L/N$ below the displayed upper bound on $\varepsilon$. Finer grids are also admissible and use more qubits.
\end{theorem}

The constants are far from optimal; \cref{sec:numerics} shows that much coarser grids reproduce the continuum values to many digits.

\subsection{Certification, symmetries and query access}\label{sec:certify}

The dichotomy raises four questions: how an auditor can check the phase convention it relies on, which models the random-phase argument covers, what auditors without copies can do, and what happens for models that are not diagonal.
We answer each in turn.

A canonical specification determines the honest state completely, and a fixed known state can be certified directly.

\begin{proposition}[Certifying a fixed state]\label{prop:certify}
Let every honest model ship copies of one pure state $\ket{\Omega_0}=U_0\ket{0}$, where $U_0$ is a public circuit implementable to operator-norm error $\eta_0$.
The auditor applies $U_0^\dagger$ to each of $t$ delivered copies, measures in the computational basis, and accepts iff every outcome is $0$.
It accepts honest copies with probability at least $1-2t\eta_0$.
If the delivered copies are $\E_\phi\big[\ketbra{\Omega_\phi}{\Omega_\phi}^{\otimes t}\big]$ for some distribution over pure states $\ket{\Omega_\phi}$ with $|\braket{\Omega_0|\Omega_\phi}|\le F$ for every $\phi$, it accepts with probability at most $(F^2+2\eta_0)^t$.
\end{proposition}
\begin{proof}
On one copy in state $\sigma$ the ideal test accepts with probability $\bra0U_0^\dagger\sigma U_0\ket0=\bra{\Omega_0}\sigma\ket{\Omega_0}$, and replacing $U_0$ by an implementation within $\eta_0$ changes this by at most $2\eta_0$.
For the mixture, condition on $\phi$: the copies are then independent, each accepted with probability at most $F^2+2\eta_0$.
\end{proof}

\begin{theorem}[A canonical specification exposes pancake amplitudes under any phases]\label{thm:certify}
Let the honest specification be the canonical Gaussian frequency state $\ket{\Omega_{\rho,0}}$ on a grid satisfying the conditions of \cref{thm:griddetect} with parameter $\delta$.
For every distribution over phase functions $\phi$, including pseudorandom ones, $t$ copies of $\ket{\Omega_{\tilde p_w,\phi}}$ pass the test of \cref{prop:certify} with probability at most
\[
\Big(\big(\sqrt{2\beta}\,(1+3e^{-\pi\gamma^2})+\delta\big)^2+\negl(\lambda)\Big)^t .
\]
\end{theorem}
\begin{proof}
By \cref{lem:prep} a public circuit $\hat U$ prepares $\hat U\ket0$ within $2^{-\lambda}$ of $\ket{\Omega_{\rho,0}}$. The test of \cref{prop:certify} accepts a copy $\sigma$ with probability $\bra0\hat U^\dagger\sigma\hat U\ket0$, which differs from $\bra{\Omega_{\rho,0}}\sigma\ket{\Omega_{\rho,0}}$ by at most $2^{1-\lambda}$.
Both states have non-negative amplitudes up to the phases, and the triangle inequality gives $|\braket{\Omega_{\rho,0}|\Omega_{\tilde p_w,\phi}}|\le\sum_\omega\sqrt{\rho^\Omega(\omega)\tilde p^\Omega_w(\omega)}=\braket{u_{\mathrm G}|u_w}$, the inner product of the two canonical grid states.
In the continuum, $\braket{\psi_{\mathrm G}|\tilde\psi_w}=\tilde Z^{-1/2}\int\rho(s)b(s)\,ds=\tilde Z^{-1/2}\sqrt2\beta\sum_jc_je^{-\pi\gamma^2j^2}\le\sqrt{2\beta}\,(1+3e^{-\pi\gamma^2})$, by the Fourier series of $b$ and $\tilde Z\ge\beta$ (\cref{lem:rootpancake}).
By \cref{lem:innerproduct}, the grid inner product differs from the continuum one by at most $\delta$.
\cref{prop:certify} with $F=\sqrt{2\beta}(1+3e^{-\pi\gamma^2})+\delta$ completes the proof.
\end{proof}

This is a lower bound on rejection, not a phase-independent value: nonconstant phases can reduce the overlap and increase rejection. Canonical phases maximize acceptance for these amplitudes. Unlike the QFT test, the projector need not infer a direction or verify the phases of the delivery. With an efficiently testable fixed pure reference, A4-undetectability requires negligible \emph{mean} infidelity over the provider's randomness. This does not certify the classical description $C$.

We next characterize the models to which the random-phase argument applies.
A procedure has \emph{diagonal access} to a register $R$ holding shipped copies if it acts on $R$ and on its own workspace $W$ only by unitaries of the form $\sum_{\vec\omega}\ketbra{\vec\omega}{\vec\omega}_R\otimes V_{\vec\omega}$, with efficient $V_{\vec\omega}$ on $W$, and afterwards discards $R$ or measures it in the computational basis.
Hadamard tests, and every evaluation of the QFF model, use diagonal access.

\begin{proposition}[Diagonal access]\label{prop:diagonal}
Let $\ket\Omega=\sum_\omega a_\omega\ket\omega$.
\begin{enumerate}[label=(\roman*)]
\item After any procedure with diagonal access to $t$ copies of $\ket\Omega$, the state of $W$ equals the state obtained by sampling $\omega_1,\dots,\omega_t$ independently with probabilities $|a_\omega|^2$ and running the same procedure on $\ket{\omega_1,\dots,\omega_t}$. It depends on $\ket\Omega$ only through $(|a_\omega|^2)_\omega$.
\item Conversely, a measurement $\{E_k\}$ on one copy has outcome probabilities that do not depend on the phases of $a$, for every $a$ with full support, if and only if every $E_k$ is diagonal in the computational basis.
\end{enumerate}
\end{proposition}
\begin{proof}
(i) Products of operators $\sum_{\vec\omega}\ketbra{\vec\omega}{\vec\omega}\otimes V_{\vec\omega}$ have the same form, and unitaries on $W$ alone are the case $V_{\vec\omega}=V$. The procedure therefore maps $\ket\Omega^{\otimes t}\ket{w_0}$ to $\sum_{\vec\omega}a_{\omega_1}\cdots a_{\omega_t}\ket{\vec\omega}\otimes V_{\vec\omega}\ket{w_0}$. Tracing out $R$, or measuring it in the computational basis, leaves $\sum_{\vec\omega}|a_{\omega_1}|^2\cdots|a_{\omega_t}|^2\,V_{\vec\omega}\ketbra{w_0}{w_0}V_{\vec\omega}^\dagger$.
(ii) Writing $a_\omega=|a_\omega|e^{i\phi_\omega}$, $\Pr[k]=\sum_{\omega,\omega'}|a_\omega a_{\omega'}|e^{i(\phi_{\omega'}-\phi_\omega)}(E_k)_{\omega\omega'}$. This is independent of all $\phi$ iff every off-diagonal term vanishes, which for full support means $(E_k)_{\omega\omega'}=0$ for $\omega\ne\omega'$. The converse direction is immediate.
\end{proof}

\begin{corollary}\label{cor:diagonal}
Consider any model, not necessarily a QFF model, whose training and evaluation use the shipped state $\sum_\omega a_\omega\ket\omega$ only through diagonal access.
\begin{enumerate}[label=(\roman*)]
\item \cref{thm:lift} holds for it, with $p^\Omega$ replaced by $(|a_\omega|^2)_\omega$.
\item At fixed classical code, changing only the phases of the shipped state has no effect on the model's outputs.
\item An auditor \emph{restricted to diagonal access} can simulate its measurements using samples of $(|a_\omega|^2)$. This does not hold for an unrestricted A4 auditor at fixed phases: $\ket{+}$ and $\ket{-}$ have identical computational-basis samples but one $X$ measurement distinguishes them perfectly.
\end{enumerate}
\end{corollary}
\begin{proof}
(i) The proof of \cref{thm:lift} used Hadamard tests only through \cref{lem:hadamard}, which \cref{prop:diagonal}(i) generalizes. (ii) and (iii) restate \cref{prop:diagonal}(i).
\end{proof}

Auditors without copies, even those that query the model in superposition, see nothing beyond classical samples, whatever the phase convention.
We say that the provider answers queries \emph{with diagonal access} if it answers every classical query, and implements every use of $O_h$, by a procedure with diagonal access to copies of the shipped state, the auditor's query registers being part of the workspace $W$.
Evaluating the QFF classifier by coherent Hadamard tests, and uncomputing the workspace, is of this form; for a classifier with margin $\mu$ the majority vote in the proof of \cref{lem:coherent}, taken over $O(\mu^{-2}\lambda)$ coherent tests implements $O_{h_{\mathrm r}}$ with error $e^{-\Theta(\lambda)}$. Without a margin we claim no coherent oracle.

\begin{theorem}[Query access under any phases]\label{thm:queries}
Let $p,p'$ satisfy condition (c) of \cref{thm:lift}, let the honest and backdoored trainers have diagonal access, and let the provider answer queries with diagonal access.
Then for every fixed choice of phases, and every distribution over phases, the backdoor is A1-undetectable. If, in addition, the honest and backdoored classifiers have margin $\mu\ge1/\poly(\lambda)$ and the provider implements the rounded oracles $O_{h_{\mathrm r}}$ of A2 with diagonal access and negligible error per use, the backdoor is A2-undetectable.
\end{theorem}
\begin{proof}
Fix the phases and a QPT auditor making $q$ classical or superposition queries.
Collect all copies used by training and by the answers to the $q$ queries in one register $R$, and let $W$ consist of the auditor's registers and the provider's workspace.
The auditor's own operations act on $W$ alone, which is the case $V_{\vec\omega}=V$ of diagonal access; intermediate measurements in $W$ can be deferred to the end.
The whole experiment is therefore a procedure with diagonal access to $R$, and by \cref{prop:diagonal}(i) the auditor's output has the same distribution as in the experiment where $R$ holds independent classical samples of $p^\Omega$ (respectively $p'^\Omega$) in the computational basis.
That experiment is a QPT algorithm given polynomially many samples, and an auditor with non-negligible advantage contradicts (c).
Averaging over the phases preserves the conclusion.
\end{proof}

\Cref{thm:queries} does not need conditions (a) and (b) of \cref{thm:lift}: no twirl is involved, because the auditor never holds a copy.
An oracle that returns $\kappa_p(\delta)$ to $\poly(n)$ bits of precision is not an access mode available to users of the QFF model, and it is much stronger than samples.
By \cref{prop:pancake-kernel} the honest and pancake kernels differ by $e^{-O(n)}$ at generic points, which such an oracle reveals.

We now drop the restriction to diagonal access.
Let $G$ be a compact group with a unitary representation $g\mapsto U_g$ on the frequency register, and let $\mu$ be its Haar measure.
A trainer is \emph{$G$-invariant} if, for every $g\in G$ and every state $\ket\Omega$ it is run on, its classical outputs (the transcript $C$ and every later evaluation) have the same distribution on copies of $U_g\ket\Omega$ as on copies of $\ket\Omega$.
Every diagonal-access trainer is invariant under the group of diagonal unitaries, by \cref{prop:diagonal}(i); a model that applies non-diagonal unitaries to the shipped state generally has a smaller symmetry group.
A \emph{$G$-symmetric specification} allows the honest provider to ship $U_g\ket{\Omega_0}$ for any $g\in G$.
A keyed family $\{U_k\}\subseteq\{U_g\}$ is \emph{$G$-pseudorandom} for $\ket\Omega$ if, for every polynomial $s$, the states $\E_k\big[(U_k\ketbra\Omega\Omega U_k^\dagger)^{\otimes s}\big]$ and $\mathcal T_s(\Omega)=\E_{g\sim\mu}\big[(U_g\ketbra\Omega\Omega U_g^\dagger)^{\otimes s}\big]$ are computationally indistinguishable.
For the diagonal phase group, qPRF phases are pseudorandom by the first step of the proof of \cref{thm:lift}; for the full unitary group of a subspace, pseudorandom unitaries~\cite{MH25} are.

\begin{theorem}[Auditability is decided by the twirl]\label{thm:symmetry}
Let $\Train$ be $G$-invariant, let the honest provider ship $U_k\ket{\Omega_0}$ and the backdoored provider ship $U_k\ket{\Omega_1}$ with the same code, for a family $\{U_k\}$ that is $G$-pseudorandom for both states, and let $\rho_{C,b}$ be the distribution of the transcript when training on $\ket{\Omega_b}$.
\begin{enumerate}[label=(\roman*)]
\item The backdoor is A4-undetectable if and only if $\rho_{C,0}\otimes\mathcal T_t(\Omega_0)$ and $\rho_{C,1}\otimes\mathcal T_t(\Omega_1)$ are computationally indistinguishable for every polynomial $t$.
\item The randomization does not affect effectiveness: for every key, the backdoored model behaves as the model trained on $\ket{\Omega_1}$.
\item If $\ket{\Omega_1}=U_h\ket{\Omega_0}$ for some $h\in G$, and $C$ is produced by the honest code, the backdoored model's behavior has exactly the honest distribution. A key that selects a group element, such as the key of a pseudorandom state or unitary in $G$, therefore gives its holder no control over the outputs.
\end{enumerate}
\end{theorem}
\begin{proof}
Let $T$ be the number of copies used by training.
Given the key, the auditor's view is $\mathrm{Tr}_{\mathrm{train}}$ of the training channel applied to the first $T$ of $T+t$ copies of $U_k\ket{\Omega_b}$.
Since the training channel is efficient, $G$-pseudorandomness with $s=T+t$ shows that the average of this view over $k$ is computationally indistinguishable from the same expression with $k$ replaced by $g\sim\mu$.
For fixed $g$, training on copies of $U_g\ket{\Omega_b}$ produces $C$ with distribution $\rho_{C,b}$ by invariance, and the remaining $t$ copies are independent of the training copies.
The joint state is therefore $\rho_{C,b}\otimes(U_g\ketbra{\Omega_b}{\Omega_b}U_g^\dagger)^{\otimes t}$, and averaging over $g$ gives $\rho_{C,b}\otimes\mathcal T_t(\Omega_b)$.
The auditor's views are thus computationally indistinguishable from $\rho_{C,b}\otimes\mathcal T_t(\Omega_b)$ for $b=0,1$, which proves both directions of (i).
(ii) and (iii) are restatements of invariance, applied to $\ket{\Omega_1}$ and to $U_h\ket{\Omega_0}$.
\end{proof}

\Cref{thm:symmetry} contains the previous results as its two extremes.
For the diagonal phase group, $\mathcal T_t(\Omega)$ is the state $\rho_t$ of \cref{lem:twirl}, which is close to symmetrized classical samples, and (i) reduces to \cref{thm:lift}.
If $G$ is trivial and $\ket{\Omega_0}$ has a public preparation circuit, \cref{prop:certify} shows that the backdoor can be A4-undetectable only if $1-|\braket{\Omega_0|\Omega_1}|^2$ is negligible; the $T+q$ copies used for training and evaluation are then within negligible trace distance of honest ones, and any effective backdoor must be planted in the classical part $C$.
Between the extremes, the question for a concrete model is to determine its symmetry group and to compare the twirled states.
By (iii), a key hidden in a symmetry of the model is useless to the attacker, and a pseudorandom-state key can help only if it moves the shipped state off the orbit of the honest one, where (i) decides whether it is caught.

Three points of \cref{thm:symmetry} matter in applications. The same group element acts on all $t$ copies; it is not drawn afresh for each copy. The twirl arises only if the provider actually randomizes, and even a nontrivial twirl can leave the two cases distinguishable, which is what part (i) decides. If the fiducial itself is chosen at random, the joint view must be averaged over that choice as a whole, not copy by copy.
This mirrors the dichotomy for LWE states with Gaussian amplitudes, which are easier with known phases and hard with unknown ones~\cite{CHLLT23}.
A buyer who wants to audit a quantum-delivered model should therefore insist on a specification that fixes the delivered state, canonical phases included.

\subsection{Two feature-map applications}\label{sec:dlp}

We now apply \cref{thm:symmetry} to two feature maps: the covariant kernels of Glick et al.~\cite{GGCKKGT24}, which contain the discrete-logarithm kernel of Liu, Arunachalam and Temme~\cite{LAT21}, and the feature map of Havl\'i\v{c}ek et al.~\cite{Havlicek19}. Only the first carries a speed-up claim that we use, and it is conditional on the hardness of the discrete logarithm~\cite{LAT21}; for the second, classical hardness of the kernel is conjectured~\cite{Havlicek19}, and our result about it is a certification bound, not a speed-up.
A covariant kernel is defined by a unitary representation $x\mapsto D(x)$ of a group on a register and a fiducial state $\ket\psi$, which Glick et al.~\cite{GGCKKGT24} train by kernel alignment, as $k_\psi(x,x')=|\bra\psi D(x)^\dagger D(x')\ket\psi|^2$.
More generally, a feature map $x\mapsto V(x)$ and a fiducial state define $k_\psi(x,x')=|\bra\psi V(x)^\dagger V(x')\ket\psi|^2$.
We consider providers that ship the fiducial state.
A \emph{feature-map trainer} uses copies of $\ket\psi$ only by applying operators $V(x)$, controlled or not, and swap tests between registers that hold feature-transformed copies of the shipped state, with measurements only on control and workspace qubits; a swap test on $V(x)\ket\psi$ and $V(x')\ket\psi$ accepts with probability $\frac12(1+k_\psi(x,x'))$. Swap tests against an untransformed public reference are excluded: such a test distinguishes $\ket\psi$ from $W\ket\psi$ even when $W$ commutes with every $V(x)$, as the trivial feature map with fiducials $\ket0$ and $\ket1$ shows.

\begin{proposition}[Symmetries of feature-map models]\label{prop:covariant}
Every feature-map trainer is $G$-invariant for the unitary group $G$ of the commutant $\{W:WV(x)=V(x)W\ \forall x\}$.
For a covariant kernel with $D\cong\bigoplus_\lambda\pi_\lambda\otimes I_{m_\lambda}$ and inequivalent irreducible $\pi_\lambda$, $G\cong\prod_\lambda U(m_\lambda)$ acting on the multiplicity spaces.
In particular, if $D$ is irreducible then $G$ consists of global phases, and if the group is abelian and every character occurs at most once then $G$ is the group of unitaries diagonal in the joint eigenbasis of the $D(x)$.
\end{proposition}
\begin{proof}
For $W\in G$, $V(x)W\ket\psi=WV(x)\ket\psi$, and the controlled swap commutes with $W\otimes W$; every register entering a swap test carries a copy, and with it a factor $W$. Every operation of the trainer therefore commutes with $W^{\otimes T}$, and the outcome distribution on copies of $W\ket\psi$ equals that on copies of $\ket\psi$.
The structure of the commutant is Schur's lemma, and the special cases are $m_\lambda=1$ for one or for every $\lambda$, with one-dimensional $\pi_\lambda$ in the abelian case.
\end{proof}

\begin{proposition}[Scalar commutant of the feature map of Havl\'i\v{c}ek et al.~\cite{Havlicek19}]\label{prop:zz}
Let $U(x)=\exp\big(i\sum_kx_kZ_k+i\sum_{k<l}(\pi-x_k)(\pi-x_l)Z_kZ_l\big)$ on $r$ qubits and $V(x)=U(x)H^{\otimes r}U(x)H^{\otimes r}$, for $x\in(0,2\pi]^r$.
The operators $V(x)$ generate the full matrix algebra, and the commutant consists of scalars.
Separately, suppose the specification fixes an exactly preparable public fiducial $\ket{\psi_0}$, such as $\ket{0^r}$. If, with the same classical part, a shipped $\ket{\psi_1}$ changes some output probability by $\Delta$ in an evaluation using $s$ copies, the ideal test of \cref{prop:certify} rejects with probability at least $\Delta^2/s$ per copy.
\end{proposition}
\begin{proof}
At $x=\pi\mathbf 1$ every quadratic term vanishes and $e^{i\pi z}=-1$ for $z=\pm1$, which gives $U(\pi\mathbf 1)=(-1)^rI$ and $V(\pi\mathbf 1)=I$.
At $x=\pi\mathbf 1+te_k$ the quadratic terms still vanish and $U=(-1)^re^{itZ_k}$, hence $V=e^{itZ_k}e^{itX_k}$, using $H^{\otimes r}Z_kH^{\otimes r}=X_k$.
For $t=\pi/2$ this is $-Z_kX_k$, a multiple of $Y_k$. For $t=\pi/4$ and $t=3\pi/4$ it is $\frac12(I+i(X_k+Z_k-Y_k))$ and $\frac12(I-i(X_k+Z_k+Y_k))$, using $Z_kX_k=iY_k$.
The algebra therefore contains $Y_k$ and $X_k+Z_k$, the product $Y_k(X_k+Z_k)=i(X_k-Z_k)$, and with it $X_k$ and $Z_k$, for every $k$. Products of single-qubit Paulis span all operators, and only scalars commute with all operators.
For the last claim, write $F=|\braket{\psi_0|\psi_1}|^2$. The evaluation uses $s$ copies, and its output distributions on $\ket{\psi_0}^{\otimes s}$ and $\ket{\psi_1}^{\otimes s}$ differ in total variation by at most the trace distance $\sqrt{1-F^s}$, hence $F^s\le1-\Delta^2$ and $1-F\ge1-(1-\Delta^2)^{1/s}\ge\Delta^2/s$. The test accepts one copy with probability $F$.
\end{proof}

The scalar commutant excludes nontrivial unitaries commuting with \emph{all} feature operators. It does not exclude additional invariances of a trainer that measures only some outputs. The projection guarantee uses the public reference, not a converse to \cref{prop:covariant}.
The discrete-logarithm kernel lies at the other end.
Let $p$ be a prime, $N=p-1$, $g$ a public generator of $\mathbb Z_p^*$, and $n\ge1$.
Inputs are $x\in(\mathbb Z_p^*)^n$, the register holds $n$ elements of $\mathbb Z_p^*$, and $D(x)\ket{y_1,\dots,y_n}=\ket{x_1y_1,\dots,x_ny_n}$, the feature map of Liu, Arunachalam and Temme~\cite{LAT21} in each coordinate.
For $j\in\mathbb Z_N^n$ let $\ket{\chi_j}=N^{-n/2}\sum_{a\in\mathbb Z_N^n}e^{2\pi i\langle j,a\rangle/N}\ket{g^{a_1},\dots,g^{a_n}}$.
Writing $\mathrm{dlog}(x)\in\mathbb Z_N^n$ for the coordinatewise discrete logarithm, $D(x)\ket{\chi_j}=e^{-2\pi i\langle j,\mathrm{dlog}(x)\rangle/N}\ket{\chi_j}$, and the characters $j$ are distinct.
By \cref{prop:covariant}, $G$ is the group of unitaries diagonal in the basis $\{\ket{\chi_j}\}$, and a feature-map trainer sees the shipped state only through its spectrum $p(j)=|\braket{\chi_j|\psi}|^2$.

Identify $j$, taken in $\{-N/2,\dots,N/2-1\}^n$, with the grid point $\omega_j=\varepsilon(j+\frac12\mathbf 1)$ of \cref{sec:qff} for $\varepsilon=L/N$.
For a density $p$ we use two amplitude conventions: the point values $p^\Omega$ of \cref{sec:qff}, and the \emph{cell masses} $p^{\mathrm c}(\omega_j)$, the probability that a sample of $p$ conditioned on the box $[-\frac L2,\frac L2)^n$ lies in the cell of $\omega_j$.
Let $\ket{\Psi_{p,\phi}}=\sum_j\sqrt{p^\Omega(\omega_j)}\,e^{2\pi i\phi(\omega_j)/q}\ket{\chi_j}$, and define $\ket{\Psi^{\mathrm c}_{p,\phi}}$ in the same way with $p^{\mathrm c}$.
Then, for either convention and every $\phi$,
\[
\begin{aligned}&\bra{\Psi_{p,\phi}}D(x)^\dagger D(x')\ket{\Psi_{p,\phi}}\\&\quad=e^{i\theta}\,\E_{\omega}\big[e^{-2\pi i\langle\omega,\mathrm{dlog}(x^{-1}x')\rangle/L}\big]\end{aligned}
\]
for a phase $\theta$ that depends only on the data, where $\omega$ is drawn from the corresponding grid distribution.
The model is therefore the QFF model of \cref{sec:qff} applied to the discrete logarithms of the data, scaled by $1/L$.
The unitary $F:\ket{\chi_j}\mapsto\ket{\omega_j}$ is efficient on a quantum computer, by Shor's algorithm~\cite{Shor97} for $\ket{g^a}\mapsto\ket a$ and the approximate Fourier transform over $\mathbb Z_N$~\cite{Kitaev95}.
For $p=\rho$ and canonical phases the fiducial state is, in the basis $\ket{g^a}$, a Gaussian window over the exponents, a smooth analogue of the interval state of Liu, Arunachalam and Temme~\cite{LAT21}.
The results of \cref{sec:construction,sec:gridproofs} use only that $N$ is even, not that it is a power of two.

The honest model has a quantum advantage, conditional on the hardness of the discrete logarithm, on the learning task of Liu, Arunachalam and Temme~\cite{LAT21}: inputs $x$ are uniform in $\mathbb Z_p^*$, and the concept $f_s$ labels $x$ with $+1$ if and only if $\mathrm{dlog}(x)\in[s,s+\frac{p-3}2]$. Assuming that the discrete logarithm is hard, no efficient classical algorithm learns this class with accuracy $\frac12+1/\poly(\log p)$~\cite{LAT21}.
We embed it in our model by setting the remaining coordinates to $1$, which leaves the task unchanged.

\begin{proposition}[Quantum advantage of the honest model]\label{prop:advantage}
Let $\varepsilon\le\min\{1/500,\,1/(2\sqrt{\ln N})\}$ and $L=\varepsilon N\ge1000$ with $Ne^{-\pi L^2/4}\le10^{-3}$, and let the honest provider ship $\ket{\Psi^{\mathrm c}_{\rho,\phi}}$ for any $\phi$.
Draw $m=\lceil62\ln(1/\delta)/\varepsilon\rceil$ labeled examples $(x^{(i)},y_i)$, with $x^{(i)}=(x_1^{(i)},1,\dots,1)$ and $y_i=f_s(x_1^{(i)})$, and classify $x$ by $\mathrm{sign}\sum_iy_i\hat k(x,x^{(i)})$, where every kernel entry is estimated by swap tests to additive accuracy $0.1\varepsilon$ with failure probability $\delta/m$.
Let $R(S)$ be the test error of the classifier trained on the sample $S$, the probability over a uniform test input and the swap-test outcomes of a wrong prediction. Then $\E_SR(S)\le4\varepsilon+2\delta+2/N$. Moreover, for $\eta,a\in(0,1)$ and $\delta=\eta a/2$, $\Pr_S[R(S)>4\varepsilon+2/N+a]\le\eta$. One prediction uses $O(m\varepsilon^{-2}\ln(m/\delta))$ swap tests.
\end{proposition}
\begin{proof}
On these inputs only the first coordinate differs, and the cell masses of $\rho$ are a product over coordinates, which gives $k(x,x')=K(d)$ with $K(d)=|\kappa_1(d/L)|^2$, $d$ the centered representative of $\mathrm{dlog}(x_1)-\mathrm{dlog}(x_1')$, and $\kappa_1(u)=\sum_jP_je^{2\pi i\varepsilon(j+\frac12)u}$ for the one-dimensional cell masses $P_j$.
Up to the box conditioning, which changes $P$ by at most $e^{-\pi L^2/4}$ in total variation, $P_j=\varepsilon f(\varepsilon(j+\frac12))$ with $f=\rho*\varepsilon^{-1}\mathbb 1_{[-\varepsilon/2,\varepsilon/2]}$, and $\hat f(\xi)=e^{-\pi\xi^2}\,\mathrm{sinc}(\pi\varepsilon\xi)$.
For the unconditioned masses Poisson summation gives the modulus $\big|\sum_{l\in\mathbb Z}(-1)^l\hat f(u-l/\varepsilon)\big|$. For $|u|\le1/(2\varepsilon)$ the terms $l\ne0$ have total modulus at most $2.1e^{-\pi/(4\varepsilon^2)}\le2.1N^{-\pi}$, while the central sinc factor lies in $[2/\pi,1]$. Conditioning changes the characteristic function by at most twice the omitted probability. Put $\zeta=2.1e^{-\pi/(4\varepsilon^2)}+2e^{-\pi L^2/4}$; the assumptions give $N\zeta<0.01$. Hence
\[
\tfrac4{\pi^2}e^{-2\pi(d/L)^2}-3\zeta\le K(d)\le e^{-2\pi(d/L)^2}+3\zeta
\]
for $|d|\le N/2$. Fix a test input whose discrete logarithm $b$ is at circular distance at least $L$ from both endpoints of the interval, and let $Z_i=y_iK(b-b_i)$. Writing $y$ for the label of $b$, $N\,\E[yZ_i]\ge\sum_{|d|<L}K(d)-\sum_{|d|\ge L}K(d)$.
Comparing the sums with integrals, $\sum_{|d|<L}e^{-2\pi d^2/L^2}\ge0.7068L-1$ and $\sum_{|d|\ge L}e^{-2\pi d^2/L^2}\le0.004+0.0003L$, hence $\mu:=\E[yZ_i]\ge0.28\,\varepsilon$ for $L\ge1000$, using $L/N=\varepsilon$ and $N\zeta\le0.01$.
Likewise $\E[Z_i^2]\le N^{-1}\sum_dK(d)^2\le0.51\,\varepsilon$.
Bernstein's inequality gives $\Pr[\sum_iyZ_i\le m\mu/2]\le\exp\big(-m\mu^2/(8\E Z_i^2+8\mu/3)\big)\le\exp(-0.0162\,m\varepsilon)\le\delta$.
The estimation errors change the sum by at most $0.1m\varepsilon<m\mu/2$ except with probability $\delta$, and the prediction is correct except with probability $2\delta$.
This holds for every such test input, with probability over $S$ and the swap tests. A uniformly random input lies within distance $L$ of an endpoint with probability at most $(4L+2)/N=4\varepsilon+2/N$, and averaging gives the bound on $\E_SR(S)$.
For the second claim write $R(S)\le4\varepsilon+2/N+R_{\mathrm{int}}(S)$, where $R_{\mathrm{int}}(S)$ is the error probability restricted to the other test inputs; then $\E_SR_{\mathrm{int}}(S)\le2\delta=\eta a$, and Markov's inequality gives $\Pr_S[R_{\mathrm{int}}(S)>a]\le\eta$.
Each swap test estimates $(1+K)/2$, and Hoeffding's inequality gives the number of tests.
\end{proof}

With $\varepsilon\le0.002$ and $\delta\le0.0003$ the expected accuracy is at least $0.99$, and with $a=0.001$ and $\delta=\eta a/2$ the accuracy is at least $0.99$ with probability $1-\eta$ over the training sample, matching the guarantee of Liu, Arunachalam and Temme~\cite{LAT21} for their interval fiducial, while every efficient classical learner is limited to $\frac12+1/\poly$. The bound does not hold for every sample: if all $m$ training points equal $s-1$, an event of probability $N^{-m}$, the symmetry $K(d)=K(-d)$ gives identical predictions at reflected inputs with opposite labels, and $R(S)\ge\frac12-\frac1N$.
The backdoor below uses all $n$ registers of the shipped state, but the learning task is the one-dimensional task of Liu, Arunachalam and Temme~\cite{LAT21}.

\begin{theorem}[The discrete-logarithm kernel: hidden or caught]\label{thm:dlp}
Let $\gamma\ge2\sqrt n$, $1/\poly(n)\le\beta\le1/\log\lambda$ with $\gamma/\beta\le\poly(n)$, and $\lambda\le n\le\poly(\lambda)$.
Let $\varepsilon\le\min\{\beta/(\sqrt n(\gamma+1)),\,1/(2\sqrt{\ln N})\}$ be inverse-polynomial and let $p$ be a prime with $N=p-1$ superpolynomial; set $L=\varepsilon N$.
We take $\log_2N\le\poly(\lambda)$; then each copy has $n\log_2N=\poly(\lambda)$ qubits and any $\poly(\lambda)$ copies together have $\poly(\lambda)$ qubits; the key $w$ is held to the precision of \cref{lem:keyprecision}. All three parts concern the same cell-mass states, which are efficiently preparable by \cref{lem:prep} composed with $F^\dagger$; only the phase policy differs between (i) and (iii).
\begin{enumerate}[label=(\roman*)]
\item\emph{Hidden (cell masses).} Let the honest provider ship $\ket{\Psi^{\mathrm c}_{\rho,\phi}}$ and the backdoored provider ship $\ket{\Psi^{\mathrm c}_{\tilde p_w,\phi}}$, with the same feature-map trainer. If the provider takes $\phi=F_k$ for a fresh qPRF key shared across that shipment, the delivery is A4-undetectable under \cref{ass:clwe} and qPRF security.
\item\emph{Effective.} Let $c$ be $L\gamma w$ rounded to $\mathbb Z^n$ and $\Activate(x,w)=(x_ig^{c_i})_i$. For all inputs $x,z$,
\[
\big|\tilde k(\Activate(x,w),z)-\tilde k(x,z)\big|\le15\beta+\negl(\lambda),
\]
whereas the honest kernel satisfies $k(\Activate(x,w),x)\le e^{-2\pi(\gamma-1)^2}+\negl(\lambda)$.
\item\emph{Caught (same encoding).} Suppose the specification fixes the canonical cell-mass fiducial $\ket{\Psi^{\mathrm c}_{\rho,0}}$, and that $\varepsilon\le2\theta^2\beta/(\gamma\sqrt n)$ for some $\theta\in(0,\frac12]$. Then $t$ copies of $\ket{\Psi^{\mathrm c}_{\tilde p_w,\phi}}$, with any shared $\phi$, pass the test of \cref{prop:certify} with probability at most $(A_\theta^2+\negl(\lambda))^t$, where, with $\eta_\beta=3e^{-\pi/(8\beta^2)}$,
\[
\begin{aligned}A_\theta={}&\sqrt{2\beta}\,(1+5e^{-\pi\gamma^2})(1+2\theta)\\&\times\Big(1+(2\sqrt2\theta+\sqrt2\theta^2)(1+\eta_\beta)+\frac{\eta_\beta}{\sqrt2\beta}\Big).\end{aligned}
\]
In particular, for $\theta=\theta(\lambda)\to0$ the rejection probability per copy is at least $1-2\beta-o(1)$, the value of \cref{thm:certify}. Averaging over $\phi$ preserves the bound.
\end{enumerate}
\end{theorem}
\begin{proof}
(i) By \cref{prop:covariant}, the trainer is invariant under the finite group of phases $\sum_je^{2\pi i\theta_j/q}\ketbra{\chi_j}{\chi_j}$, $\theta\in\mathbb Z_q^{\Omega}$, and the qPRF phases, applied through $F$, are pseudorandom for this group as in the first step of the proof of \cref{thm:lift}.
As in the proof of \cref{thm:symmetry}, the auditor's view is computationally indistinguishable from the training channel applied to the first $T$ registers of $(F^\dagger)^{\otimes(T+t)}\rho_{T+t}F^{\otimes(T+t)}$, with $\rho_{T+t}$ the state of \cref{lem:twirl} for the cell masses.
We verify the three conditions of \cref{thm:lift} for cell masses.
(a)~This is \cref{lem:prep} for cell masses, followed by $F^\dagger$, which is implemented to negligible error by Shor's algorithm and the approximate Fourier transform.
(b)~Every cell mass is at most $\varepsilon^n\sup\tilde p_w/(1-\negl)\le1.03\,\varepsilon^n/\beta$ by \cref{lem:rootpancake}, which is negligible since $\varepsilon\le\frac12$ and $n\ge\lambda$; the Gaussian case is similar.
(c)~A cell-mass sample is exactly a box-conditioned sample rounded to its cell, and conditioning changes the distribution by at most $1.03\,n\,e^{-\pi L^2/4}/\beta$, which is negligible as $L$ is superpolynomial. Samples are therefore simulable from samples of $H_{w,\beta,\gamma}$ (respectively $\cD_{\R^n}$), using \cref{lem:rootpancake}, and \cref{ass:clwe} applies.
By \cref{lem:twirl} and (b), the view is negligibly close to one computed efficiently from $T+t$ samples (\cref{lem:sym}), and (c) completes the proof.

(ii) Let $y$ be a sample of $\tilde p_w$ conditioned on the box, $r(y)$ its cell center and $s=y-r(y)$, with $\|s\|\le\varepsilon\sqrt n/2$.
By the identity above, $\tilde k(x,z)=|\E[e^{2\pi i\langle r(y),u\rangle}]|^2$ with $u$ the scaled difference of discrete logarithms, and activation replaces $u$ by $u+c/L$, where $c/L=\gamma w+\eta$ and $\|\eta\|\le\sqrt n/(2L)$.
Hence the kernel amplitude changes by at most $\E|e^{2\pi i\langle r(y),c/L\rangle}-1|\le2\pi\,\E\,\mathrm{dist}(\langle r(y),c/L\rangle,\mathbb Z)$, uniformly in $u$, and
\[
\begin{aligned}\mathrm{dist}(\langle r(y),c/L\rangle,\mathbb Z)\le{}&\mathrm{dist}(\gamma\langle y,w\rangle,\mathbb Z)\\&+|\langle y,\eta\rangle|+\|s\|(\gamma+1).\end{aligned}
\]
The last term is at most $\beta/2$ by the condition on $\varepsilon$, and $\E|\langle y,\eta\rangle|\le\|\eta\|(1.03n/(2\pi\beta))^{1/2}$ is negligible.
For the first term, let $\hat b(t)=\sum_k\rho_{\sqrt2\beta}(t-k)$, $h(t)=\hat b(t)^2\mathrm{dist}(t,\mathbb Z)$, and let $\bar h$ denote the average over a period.
Projecting onto $w$, $\E[\mathrm{dist}(\gamma\langle y,w\rangle,\mathbb Z)]=\tilde Z^{-1}\int\rho(s)h(\gamma s)ds+\negl$.
Poisson summation gives $\int\rho(s)h(\gamma s)ds\le\bar h(1+3e^{-\pi\gamma^2})$, because $|\hat h_l|\le\bar h$ for $h\ge0$, and in the same way $\tilde Z\ge\overline{\hat b^2}(1-3e^{-\pi\gamma^2})$, where $\overline{\hat b^2}=\int_\R\rho_{\sqrt2\beta}(v)\hat b(v)dv\ge\int\rho_\beta=\beta$.
Since $\hat b\le1.01$ and $\mathrm{dist}(t,\mathbb Z)\le|t-k|$ for every $k$, $\bar h\le1.01\int_\R\rho_{\sqrt2\beta}(v)|v|dv=1.01\cdot2\beta^2/\pi$.
Hence $\E[\mathrm{dist}(\gamma\langle y,w\rangle,\mathbb Z)]\le0.65\beta+\negl$, the amplitude changes by at most $2\pi(0.65\beta+\beta/2)+\negl\le7.3\beta+\negl$, and $\big||a|^2-|b|^2\big|\le2|a-b|$ gives the bound.
For the honest kernel, the Poisson argument in the proof of \cref{prop:advantage}, applied in each coordinate with $|u_j|\le\gamma+1\le1/(2\varepsilon)$, gives $|\kappa(u)|\le e^{-\pi\|u\|^2}+2n\zeta$, and $\|c/L\|\ge\gamma-1$.

(iii) The reference circuit is \cref{lem:prep} for cell masses followed by $F^\dagger$. Write $P$ and $Q$ for the cell-mass distributions of $\rho$ and $\tilde p_w$; up to the negligible effect of box conditioning, the overlap of the shipped state with the reference is at most $\sum_c\sqrt{P_cQ_c}$ by the triangle inequality, whatever $\phi$ is.
Classify each cell by $d_c=\mathrm{dist}(\gamma\langle r_c,w\rangle,\mathbb Z)\in[0,\frac12]$ at its center $r_c$, and group the cells into bins $B_j=\{d_c\in[jh,(j+1)h)\}$ with $h=\theta\beta$. Coarse-graining does not decrease the fidelity, and therefore $\sum_c\sqrt{P_cQ_c}\le\sum_j\sqrt{P(B_j)Q(B_j)}$.
Every point of a cell lies within $\Delta=\gamma\varepsilon\sqrt n/2\le\theta^2\beta$ of the center in the variable $\gamma\langle\cdot,w\rangle$, hence $P(B_j)$ and $Q(B_j)$ are at most the probabilities that $d=\mathrm{dist}(\gamma\langle y,w\rangle,\mathbb Z)$ lies in $I_j=[jh-\Delta,(j+1)h+\Delta]$ for $y\sim\rho$, respectively $y\sim\tilde p_w$.
Projecting onto $w$ and applying Poisson summation to the nonnegative periodic function $\mathbb 1(\mathrm{dist}(t,\mathbb Z)\in I_j)$ gives $P(B_j)\le2(h+2\Delta)(1+3e^{-\pi\gamma^2})$.
For $Q$, the same argument with $\hat b(t)^2\mathbb 1(\mathrm{dist}(t,\mathbb Z)\in I_j)$, the bound $\tilde Z\ge\beta(1-3e^{-\pi\gamma^2})$ and $\hat b(d)\le\rho_{\sqrt2\beta}(d)+\eta_\beta$ for $|d|\le\frac12$ gives $Q(B_j)\le\frac{2(1+3e^{-\pi\gamma^2})}{\beta(1-3e^{-\pi\gamma^2})}\int_{I_j}g$, with the decreasing function $g=(\rho_{\sqrt2\beta}+\eta_\beta)^2$.
Hence $\sqrt{P(B_j)Q(B_j)}\le C\beta^{-1/2}(h+2\Delta)\sqrt{g(\max\{jh-\Delta,0\})}$ with $C=2(1+3e^{-\pi\gamma^2})(1-3e^{-\pi\gamma^2})^{-1/2}\le2(1+5e^{-\pi\gamma^2})$.
Comparing the sum with an integral, $\sum_jh\sqrt{g(\max\{jh-\Delta,0\})}\le(\Delta+2h)(1+\eta_\beta)+\int_0^{1/2}\sqrt g\le(\Delta+2h)(1+\eta_\beta)+\beta/\sqrt2+\eta_\beta/2$.
With $h=\theta\beta$ and $\Delta\le\theta^2\beta$ this gives $\sum_j\sqrt{P(B_j)Q(B_j)}\le A_\theta$, and \cref{prop:certify} completes the proof.
\end{proof}

All three parts use the same cell-mass encoding, and the hidden and caught cases differ only in the phase policy. The constant in (iii) approaches the point-value value $2\beta$ of \cref{thm:certify} only as $\theta\to0$; at practical spacings it is loose (\cref{sec:numerics}). For point-value states, \cref{thm:certify} applies directly through $F$. Part (ii) bounds a change in a kernel entry, not in a discrete label. For a fixed score $f(x)=b+\sum_j\alpha_j\tilde k(x,z_j)$, a sufficient condition for its sign to remain unchanged is that $|f(x)|$ exceeds the kernel-change bound times $\|\alpha\|_1$.

Fiducial states entangled with an ancilla give representations with multiplicities, and the dichotomy persists.

\begin{proposition}[Multiplicities]\label{prop:ancilla}
\begin{enumerate}[label=(\roman*)]
\item Let the discrete-logarithm register be extended by an ancilla $\mathbb C^m$, $m$ a power of two, on which $D$ acts trivially, and let $\ket\psi=\sum_j\sqrt{p(j)}\ket{\chi_j}\ket{a_j}$ with unit vectors $\ket{a_j}$. The symmetry group contains a unitary on the ancilla for every character, and a feature-map trainer sees $\ket\psi$ only through $p$. Twirling $t$ copies over independent phases and Pauli operators on the ancilla, one pair per character, gives a state within trace distance $\binom t2\sum_jp(j)^2$ of the symmetrization of $\ket{\chi_{j_1},r_1}\cdots\ket{\chi_{j_t},r_t}$ with $j_k\sim p$ and $r_k$ uniform in $[m]$, which is computed efficiently from $t$ samples of $p$. Hence \cref{thm:dlp}(i) holds for such fiducial states, with qPRF-chosen phases and Pauli operators.
\item Let $D=\pi\otimes I_m$ with $\pi$ irreducible of dimension $d\ge m$, and let $\rho_\psi$ be the reduced state of $\ket\psi$ on the first factor. The twirl of $\ket\psi^{\otimes t}$ over $I\otimes U(m)$ equals the random purification channel applied to $\rho_\psi^{\otimes t}$~\cite{TWZ25}, which is implementable to error $\delta$ in time $\poly(t,\log d,\log(1/\delta))$~\cite{PSTW25}, and $\rho_\psi^{\otimes t}$ is recovered by discarding the ancillas. Hence, with pseudorandom unitaries on the ancilla, auditing copies of the shipped state is exactly as hard as distinguishing copies of the reduced states $\rho_{\psi_0}$ and $\rho_{\psi_1}$.
\end{enumerate}
\end{proposition}
\begin{proof}
(i) $D(x)\otimes I$ is diagonal in $\{\ket{\chi_j}\}$ with distinct characters, hence its commutant is $\bigoplus_j\ketbra{\chi_j}{\chi_j}\otimes M_m$, and $\bra\psi D(x)\ket\psi=\sum_jp(j)e^{-2\pi i\langle j,\mathrm{dlog}(x)\rangle/N}$.
Expand the $t$-fold tensor power of the twirled state in the basis $\ket{\chi_J}\bra{\chi_{J'}}$, $J,J'\in(\mathbb Z_N^n)^t$.
The random phases remove every term in which $J'$ is not a permutation of $J$, as in \cref{lem:twirl}.
If the entries of $J$ are distinct and $J'=\pi J$, every character occurs once, and the Pauli twirl replaces $\ket{a_j}\bra{a_j}$ by $I/m$ between the positions of $j$ in $J$ and in $J'$. The ancilla part is therefore $P_\pi/m^t$, the permutation operator of the ancillas, which is the off-diagonal block of the symmetrization of $\ket{\chi_J}\bra{\chi_J}\otimes I/m^t$.
Averaging $\ket{r}\bra r$ over uniform $r$ gives $I/m$, and labels $(j_k,r_k)$ with distinct $j_k$ are distinct; \cref{lem:sym} then prepares the symmetrized state. The terms with repeated entries have total weight at most the collision probability. The rest of the proof of \cref{thm:dlp}(i) is unchanged.
(ii) $(I\otimes U)\ket\psi$ with Haar-random $U$ is a uniformly random purification of $\rho_\psi$ in $\mathbb C^d\otimes\mathbb C^m$, which is the output of the random purification channel~\cite{TWZ25}, and the efficient implementation is that of \cite{PSTW25}. With a family of pseudorandom unitaries~\cite{MH25} on the ancilla, the twirl is computationally indistinguishable from the Haar twirl, and the argument of \cref{thm:symmetry} applies.
\end{proof}

These cases separate three claims: which operators commute with the feature map, which ensemble the provider actually ships, and which reference the auditor can prepare. A scalar commutant settles the first question and leaves the other two open. In the irreducible-with-multiplicity case of \cref{prop:ancilla}(ii), the reduced states retain exactly the information accessible from the twirled fiducials.

\section{Proofs for the qubit grid}\label{sec:gridproofs}

This section proves \cref{lem:discretize,thm:griddetect} and the lemmas used in \cref{sec:whitebox} for the root pancakes and the grid samples.

Throughout, $n\ge1$, $\beta\le1/2$, $\gamma\ge2\sqrt n$, and the grid is $\Omega=\{\omega_k=\varepsilon(k+\tfrac12\mathbf 1):k\in K\}$ with $K=\{-N/2,\dots,N/2-1\}^n$ and $L=N\varepsilon$.
Recall $b(s)=\sum_k\rho_{\sqrt2\beta}(\gamma s-k)$, $c_j=e^{-2\pi\beta^2j^2}$ and $\eta_\beta=3e^{-\pi/(8\beta^2)}$.

\begin{proof}[Proof of \cref{lem:discretize}]
We use the absolute-convergence and Poisson assumptions of the lemma. The Gaussian and the Gaussian times the smooth periodic factor $b$ used in the grid theorem are Schwartz functions.
Let $s_k=\varepsilon^{n/2}\psi(\omega_k)$.
Since $\langle\omega_k,\xi_m\rangle=(k+\frac12\mathbf 1)\cdot m/N$, the centered DFT satisfies
\[
(F_Ns)_m=e^{i\theta_m}L^{-n/2}\sum_{k\in K}\varepsilon^n\psi(\omega_k)e^{-2\pi i\langle\omega_k,\xi_m\rangle}
\]
for phases $\theta_m$ that do not depend on $\psi$.
Poisson summation on the shifted lattice gives $\sum_{k\in\mathbb Z^n}\varepsilon^n\psi(\omega_k)e^{-2\pi i\langle\omega_k,\xi\rangle}=\sum_{a\in\mathbb Z^n}(-1)^{\langle a,\mathbf 1\rangle}\varphi(\xi+a/\varepsilon)$.
Hence, with $w_m=e^{i\theta_m}L^{-n/2}\varphi(\xi_m)$,
\[
\begin{aligned}&e^{-i\theta_m}L^{n/2}\big((F_Ns)_m-w_m\big)\\&=-\sum_{k\notin K}\varepsilon^n\psi(\omega_k)e^{-2\pi i\langle\omega_k,\xi_m\rangle}\\&\quad+\sum_{a\ne0}(-1)^{\langle a,\mathbf 1\rangle}\varphi(\xi_m+a/\varepsilon).\end{aligned}
\]
The second term has $\ell_2$ norm at most $\tau_2$.
In the first, write $k=k'+bN$ with $k'\in K$, $b\ne0$; then $e^{-2\pi i\langle\omega_{k'+bN},\xi_m\rangle}=\pm e^{-2\pi i\langle\omega_{k'},\xi_m\rangle}$ with a sign depending only on $b$ and $m$ through $\langle b,m\rangle$, and the first term is $-\sum_{b\ne0}D_bF_Ns^{(b)}$ with $s^{(b)}_{k'}=\varepsilon^{n/2}\psi(\omega_{k'+bN})$ and $D_b$ a diagonal sign matrix.
By unitarity its norm is at most $\sum_{b\ne0}\|s^{(b)}\|=\tau_1$.
Hence $\|F_Nv-w\|\le\tau_0+\tau_1+\tau_2$.

For $u\in\mathbb C^K$ let $U$ be the function equal to $L^{n/2}|u_m|$ on $D_m$ and $0$ outside $\bigcup_mD_m$, which ensures that $\|U\|_{L^2}=\|u\|$.
Let $V$ and $W$ be these functions for $F_Nv$ and $w$.
Since $\big||x|-|y|\big|\le|x-y|$, we have $\|V-W\|\le\|F_Nv-w\|$ and $\|W-|\varphi|\|\le\tau_3$.
Hence $\|V-|\varphi|\|\le\tau$, which gives $|\|v\|-1|\le\tau$ and $\tilde V=V/\|v\|$ satisfies $\|\tilde V-|\varphi|\|\le2\tau$.
For a union $E$ of cells, $\mu_{\mathrm d}(E)=\|\mathbb 1_E\tilde V\|^2$ and $\mu_{\mathrm c}(E)=\|\mathbb 1_E\varphi\|^2$, and therefore $|\mu_{\mathrm d}(E)-\mu_{\mathrm c}(E)|\le2\tau\cdot2=4\tau$.
\end{proof}

In the statement of \cref{lem:discretize}, $\tau_1$ and $\tau_2$ are taken with the grid points $\omega_{k+bN}$ and with absolute values inside the sum over $a$; the proof above uses only these.

\begin{lemma}\label{lem:rootpancake}
Let $\tilde p_w(y)=\tilde Z^{-1}\rho(y)b(\langle y,w\rangle)^2$ and $\tilde\psi_w=\sqrt{\tilde p_w}$. Then:
\begin{enumerate}[label=(\roman*)]
\item $\max_sb(s)=\sum_k\rho_{\sqrt2\beta}(k)\le1+3e^{-\pi/(2\beta^2)}\le1.01$, and $\tilde Z\ge\beta$.
\item $\widehat{\tilde\psi_w}(\xi)=\tilde Z^{-1/2}\,2^{(n+1)/2}\beta\sum_{j\in\mathbb Z}c_j\,\rho_{1/\sqrt2}(\xi-j\gamma w)$, a positive combination of Gaussians.
\item $\mathrm{TV}(\tilde p_w,p_w)\le\|\tilde\psi_w-\sqrt{p_w}\|\le2\eta_\beta/\sqrt\beta$, and $|\kappa_{\tilde p_w}(\delta)-\kappa_{p_w}(\delta)|\le4\eta_\beta/\sqrt\beta$ for all $\delta$.
\end{enumerate}
\end{lemma}
\begin{proof}
(i) By Poisson summation $b(x/\gamma)=\sqrt2\beta\sum_jc_j\cos(2\pi jx)$ has positive coefficients and is therefore maximal at integers $x$, where it equals $\sum_k\rho_{\sqrt2\beta}(k)\le1+2\sum_{k\ge1}e^{-\pi k^2/(2\beta^2)}$.
For $\tilde Z$: $\tilde Z=\|\rho_{\sqrt2}(s)b(s)\|^2_{L^2(\R)}$ equals the squared norm of the one-dimensional transform in (ii), $\int|2\beta\sum_jc_j\rho_{1/\sqrt2}(t-j\gamma)|^2dt$, which is at least the sum of the diagonal terms $4\beta^2\sum_jc_j^2\int e^{-4\pi t^2}dt=2\beta^2\sum_je^{-4\pi\beta^2j^2}$ because all cross terms are non-negative.
By Poisson summation $\sum_je^{-4\pi\beta^2j^2}\ge1/(2\beta)$, hence $\tilde Z\ge\beta$.
(ii) Write $y=sw+y_\perp$; $\tilde\psi_w$ is the product of $\rho_{\sqrt2}(y_\perp)$ and $\tilde Z^{-1/2}\rho_{\sqrt2}(s)b(s)$. The first factor transforms to $2^{(n-1)/2}\rho_{1/\sqrt2}(\xi_\perp)$, and, as in the proof of \cref{thm:detect}, the second to $\tilde Z^{-1/2}2\beta\sum_jc_j\rho_{1/\sqrt2}(t-j\gamma)$.
(iii) The proof of \cref{thm:detect} gives $\|\sqrt Z\sqrt{p_w}-\sqrt{\tilde Z}\tilde\psi_w\|\le\eta_\beta$, and for unit vectors $\|x-y\|\le2\|\sqrt Zx-\sqrt{\tilde Z}y\|/\sqrt Z\le2\eta_\beta/\sqrt\beta$.
Moreover $\mathrm{TV}(|x|^2,|y|^2)=\frac12\int||x|^2-|y|^2|\le\frac12\|x-y\|\|x+y\|\le\|x-y\|$, and $|\kappa_p-\kappa_q|\le\|p-q\|_1=2\mathrm{TV}(p,q)$.
\end{proof}

We treat both frequency states together. Let
\[
\varphi(\xi)=A\sum_jc_j\rho_{1/\sqrt2}(\xi-\zeta_j),\quad 0\le\psi(y)\le B\rho_{\sqrt2}(y),
\]
with, for the honest state, $A=2^{n/2}$, only $j=0$, $c_0=1$, $\zeta_0=0$, $B=1$; and for the root-pancake state, $A=\tilde Z^{-1/2}2^{(n+1)/2}\beta$, $\zeta_j=j\gamma w$, $B=1.01/\sqrt\beta$ (\cref{lem:rootpancake}).
Let $\bar A=2^{-n/2}A$ and $S_c=\sum_jc_j$. Then $\bar AS_c=1$ for the honest state, and for the pancake state $\bar A\le\sqrt{2\beta}$, $S_c\le1+1/(\sqrt2\beta)\le1.21/\beta$ and $\bar AS_c\le1.71/\sqrt\beta$.
We use two elementary facts.
\begin{itemize}[leftmargin=*]
\item[(R)] For $a>0$, $c\in\R^n$ and $\Delta>0$: $\Delta^n\sum_{m\in\mathbb Z^n}e^{-\pi a\|\Delta m-c\|^2}\le(a^{-1/2}+\Delta)^n$, since a Riemann sum of a unimodal function is at most its integral plus its maximum times the step.
\item[(T)] If $x_r\ge0$ satisfy $x_{r}/x_1\le e^{-(r-1)}$ for $r\ge2$, then $\sum_{r\ge1}x_r\le1.6\,x_1$.
\end{itemize}

\begin{proposition}\label{prop:tau}
Let $\delta\in(0,1)$, $\kappa=\sqrt{(32/\pi)\,(n+\ln(10^4/(\beta\delta^2)))}$, and suppose
\[
\begin{gathered}\varepsilon\le\min\Big\{\frac12,\ \frac{\beta}{\gamma\kappa}\Big\},\\
L\ge\max\Big\{\frac{305\,n}{\sqrt\beta\,\delta},\ 2.26\sqrt{1.43n+\ln\frac{40}{\sqrt\beta\,\delta}}\Big\}.\end{gathered}
\]
Then for both states, with $v_k=\varepsilon^{n/2}\psi(\omega_k)$, the quantities of \cref{lem:discretize} satisfy $\tau_0=0$ and $\tau\le\delta/4$.
\end{proposition}

\begin{proof}
We show $\tau_1\le\delta/12$, $\tau_2\le\delta/24$ and $\tau_3\le\delta/12$. Note that the hypotheses imply $L\ge4n$, $\pi/(8\varepsilon^2)\ge16n\kappa^2\cdot\pi/8\ge5(n+1)$ and $\varepsilon\le1/(4\sqrt n)$.

\emph{$\tau_1$.} Points of block $b$ have $\|y\|\ge\|y\|_\infty\ge L(r-\frac12)$ with $r=\|b\|_\infty$, hence
\[
\rho(y)\le e^{-\pi\|y\|^2/2}e^{-\pi L^2(r-1/2)^2/2}.
\]
By (R), $\varepsilon^n\sum_ye^{-\pi\|y\|^2/2}\le(\sqrt2+\varepsilon)^n$, and at most $(2r+1)^n$ blocks have $\|b\|_\infty=r$. Thus
\[
\tau_1\le B(\sqrt2+\varepsilon)^{n/2}\sum_{r\ge1}(2r+1)^ne^{-\pi L^2(r-1/2)^2/4}.
\]
When $\pi L^2/4\ge n+1$, the ratio of the $r$-th to the first term is
\[
\begin{aligned}\Big(\frac{2r+1}3\Big)^ne^{-\pi L^2(r^2-r)/4}&\le e^{\frac{2n}{3}(r-1)-(n+1)(r^2-r)}\\&\le e^{-(r-1)},\end{aligned}
\]
and by (T)
$\tau_1\le1.6\,B\,(1.39\cdot3)^ne^{-\pi L^2/16}\le1.62\,\beta^{-1/2}4.17^ne^{-\pi L^2/16}$, which is at most $\delta/12$ by the second condition on $L$.

\emph{$\tau_2$.} Let $Q=[-\frac1{2\varepsilon},\frac1{2\varepsilon})^n$ and $\mathcal A(\xi)=\sum_{a\ne0}\varphi(\xi+a/\varepsilon)\ge0$.
Then $\tau_2^2\le\sup_Q\mathcal A\cdot\sum_mL^{-n}\mathcal A(\xi_m)$.
The points $\xi_m+a/\varepsilon=(m+aN)/L$ are distinct, and by (R) with $a=2$, $\Delta=1/L$, the second factor is at most $AS_c(2^{-1/2}+1/L)^n\le e\bar AS_c$, using $L\ge\sqrt2n$.
For the first factor, let $R=1/(4\varepsilon)$.
If $\|\zeta_j\|\le R$ then for $\xi\in Q$, $\|\xi+a/\varepsilon-\zeta_j\|\ge(\|a\|_\infty-\frac12)/\varepsilon-R\ge\|a\|_\infty/(4\varepsilon)$, and by (T) as for $\tau_1$, $\sum_{a\ne0}\rho_{1/\sqrt2}(\xi+a/\varepsilon-\zeta_j)\le1.6\cdot3^ne^{-\pi/(8\varepsilon^2)}$.
If $\|\zeta_j\|>R$ (hence $|j|>R/\gamma$), then $\sum_a\rho_{1/\sqrt2}(\xi+a/\varepsilon-\zeta_j)\le(1+3e^{-\pi/(2\varepsilon^2)})^n\le1.01$, and $\sum_{|j|>R/\gamma}c_j\le2e^{-2\pi\beta^2R^2/\gamma^2}(1+\frac{\gamma}{4\pi\beta^2R})$.
Hence $\sup_Q\mathcal A\le\bar A\big[1.6\,S_c(3\sqrt2)^ne^{-\pi/(8\varepsilon^2)}+2.02\cdot2^{n/2}e^{-\pi\beta^2/(8\varepsilon^2\gamma^2)}(1+\frac{\varepsilon\gamma}{\pi\beta^2})\big]$.
With $\varepsilon\le\beta/(\gamma\kappa)$, $e^{-\pi\beta^2/(8\varepsilon^2\gamma^2)}\le e^{-\pi\kappa^2/8}=(e^{-n}\beta\delta^2/10^4)^4$, $1+\varepsilon\gamma/(\pi\beta^2)\le1.1/\beta$, and $e^{-\pi/(8\varepsilon^2)}\le e^{-2\pi n\kappa^2}$ is smaller still.
For both states $\bar A\le1$ and $\bar A S_c\le1.71/\sqrt\beta$ (the high-$j$ tail is absent for the honest state). Writing $q_*=e^{-n}\beta\delta^2/10^4$, the two terms in $\sup_Q\mathcal A$ sum to at most $5\beta^{-1}(4.25)^n q_*^4$. Thus $\tau_2^2\le e(1.71/\sqrt\beta)\,5\beta^{-1}(4.25)^n q_*^4\le(\delta/24)^2$, since $4.25e^{-4}<1$, $\delta<1$ and $\beta\le1/2$.

\emph{$\tau_3$.} The cells $D_m$ cover $[-\frac1{2\varepsilon}-\frac1{2L},\frac1{2\varepsilon}-\frac1{2L})^n\supseteq\{\|\xi\|_\infty<\frac1{4\varepsilon}\}$.
\emph{Tail part.} By Cauchy--Schwarz, $\varphi^2\le A^2S_c\sum_jc_je^{-4\pi\|\xi-\zeta_j\|^2}$. For $\|\zeta_j\|\le\frac1{8\varepsilon}$ and $\|\xi\|_\infty\ge\frac1{4\varepsilon}$ we have $\|\xi-\zeta_j\|\ge\frac1{8\varepsilon}$, and $\int_{\|u\|\ge r}e^{-4\pi\|u\|^2}du=2^{-n}\Pr[\chi^2_n\ge8\pi r^2]\le2^{-n}e^{-8\pi r^2/5}$ by \cref{lem:chi2}, valid since $8\pi r^2=\pi/(8\varepsilon^2)\ge5n$. For the other $j$, $\sum_{|j|\gamma>1/(8\varepsilon)}c_j\le2e^{-\pi\beta^2/(32\varepsilon^2\gamma^2)}(1+\frac{2\varepsilon\gamma}{\pi\beta^2})$.
Hence the tail is at most $\bar A^2S_c\big[S_ce^{-\pi/(40\varepsilon^2)}+2e^{-\pi\kappa^2/32}\cdot0.6/\beta\big]$. For both states $(\bar AS_c)^2\le2.93/\beta$ and $\bar A^2S_c\le2.42$; using $e^{-\pi/(40\varepsilon^2)}\le e^{-\pi\kappa^2/32}=q_*$ gives a bound of $(2.93+2.42\cdot1.2)q_*/\beta\le(\delta/24)^2$.
\emph{Oscillation part.} Fix $\xi\in D_m$, which means $\|\xi-\xi_m\|\le h:=\sqrt n/(2L)\le1/8$, and let $u=\xi_m-\zeta_j$.
By the mean value theorem $|\rho_{1/\sqrt2}(\xi-\zeta_j)-\rho_{1/\sqrt2}(u)|\le h\sup_{\|u'-u\|\le h}4\pi\|u'\|e^{-2\pi\|u'\|^2}$.
Using $\|u'\|^2\ge(1-\theta)\|u\|^2-(\theta^{-1}-1)h^2$ with $\theta=1/(4n)$ and $2\pi\cdot4nh^2\le2\pi n^2/L^2\le\pi/8$, the supremum is at most $1.48\cdot4\pi(\|u\|+h)e^{-2\pi(1-\theta)\|u\|^2}$.
By Cauchy--Schwarz over $j$,
\[
\begin{aligned}&\sum_m\int_{D_m}|\varphi(\xi)-\varphi(\xi_m)|^2d\xi\le h^2A^2S_c(18.6)^2\\&\qquad\times\sum_jc_j\,L^{-n}\sum_m(\|u_{m,j}\|+h)^2e^{-4\pi(1-\theta)\|u_{m,j}\|^2}.\end{aligned}
\]
Now $(\|u\|+h)^2\le2\|u\|^2+2h^2$, $\|u\|^2e^{-\pi\|u\|^2/n}\le n/(\pi e)$, and (R) with $a\ge4-2/n$, $\Delta=1/L$ and $L\ge4n$ bounds the inner Riemann sums by $2.35\cdot2^{-n}(2n/(\pi e)+2h^2)\le0.63n2^{-n}$.
Therefore the oscillation part is at most $h^2\bar A^2S_c^2\cdot346\cdot0.63n=54.5\,\bar A^2S_c^2n^2/L^2$, whose square root is at most $7.4\,\bar AS_cn/L\le12.7n/(\sqrt\beta L)\le\delta/24$ by the first condition on $L$.
Hence $\tau_3\le\delta/24+\delta/24=\delta/12$, and $\tau\le\delta/12+\delta/24+\delta/12\le\delta/4$.
\end{proof}

\begin{lemma}\label{lem:innerproduct}
Under the conditions of \cref{prop:tau}, let $u_{\mathrm G}$ and $u_w$ be the normalized canonical grid states for $\rho$ and $\tilde p_w$, with amplitudes proportional to $\rho_{\sqrt2}(\omega)$ and $\tilde\psi_w(\omega)$. Then $\big|\braket{u_{\mathrm G}|u_w}-\braket{\psi_{\mathrm G}|\tilde\psi_w}\big|\le\delta$.
\end{lemma}
\begin{proof}
The proof of \cref{lem:discretize} shows $\|F_Nv-w\|\le\tau_0+\tau_1+\tau_2$ with $w_m=e^{i\theta_m}L^{-n/2}\varphi(\xi_m)$, where the phases $\theta_m$ do not depend on $\psi$.
Let $S$ map $u\in\mathbb C^K$ to the function equal to $L^{n/2}e^{-i\theta_m}u_m$ on $D_m$ and $0$ elsewhere. Then $S$ and $SF_N$ are isometries and $\|Sw-\varphi\|\le\tau_3$, which gives $\|SF_Nv-\varphi\|\le\tau$, $|\|v\|-1|\le\tau$ and $\|SF_N(v/\|v\|)-\varphi\|\le2\tau\le\delta/2$ for each of the two states by \cref{prop:tau}.
Since $SF_N$ is an isometry, $\braket{u_{\mathrm G}|u_w}=\braket{SF_Nu_{\mathrm G}|SF_Nu_w}$, and $|\braket{a|b}-\braket{c|d}|\le\|a-c\|\|b\|+\|c\|\|b-d\|$ with $\|b\|=\|c\|=1$ bounds the difference from $\braket{\varphi_{\mathrm G}|\tilde\varphi_w}$ by $\delta$. Plancherel gives $\braket{\varphi_{\mathrm G}|\tilde\varphi_w}=\braket{\psi_{\mathrm G}|\tilde\psi_w}$.
\end{proof}

\begin{remark}
The constants are far from optimal: on small instances the actual values of $\tau_1$, $\tau_2$ and the oscillation part of $\tau_3$ are about 9 to 280 times smaller than the bounds in the proof (\cref{tab:code}), and \cref{sec:numerics} shows that grids much coarser than those required here reproduce the continuum values to many digits.
\end{remark}

\begin{proof}[Proof of \cref{thm:griddetect}]
Let $h=\sqrt n/(2L)\le1/8$ and $E=\bigcup\{D_m:\|\xi_m\|\ge\gamma/2\}$.
Points of $E$ have $\|\xi\|\ge\gamma/2-h$. The union of the \emph{unflagged grid cells} is contained in $\{\|\xi\|<\gamma/2+h\}$; this statement is not needed outside the grid.
By \cref{lem:discretize,prop:tau}, the grid test flags an honest state with probability at most $\mu_{\mathrm c}(\|\xi\|\ge\gamma/2-h)+\delta$.
Under the honest continuum distribution $\|\xi\|^2/\sigma^2\sim\chi^2_n$ with $\sigma^2=1/(8\pi)$, and $(\gamma/2-h)^2/\sigma^2\ge8\pi(\frac78)^2n\ge19n>(11+2\sqrt5)n$, hence \cref{lem:chi2} with $x=5n$ gives $e^{-5n}$.
For the root-pancake state, the grid test misses with probability at most $\Pr[|\xi_w|<\gamma/2+h]+\delta$ under $|\widehat{\tilde\psi_w}|^2$.
Repeat the proof of \cref{thm:detect} with $\eta_\beta$ replaced by $0$ (\cref{lem:rootpancake}(ii)) and $I$ replaced by $I'=(-\gamma/2-h,\gamma/2+h)$.
On $I'$, $|t-j\gamma|\ge(|j|-\frac9{16})\gamma$ for $j\ne0$, and the $j\ne0$ terms are at most $2\beta\cdot2.1e^{-2\pi(7/16)^2\gamma^2}$ pointwise, with $L^2(I')$ norm at most $4.5\beta\sqrt\gamma e^{-\pi\gamma^2/3}$. Dividing by $\sqrt{\tilde Z}\ge\sqrt\beta$ gives the claim.
\end{proof}

\begin{proposition}\label{prop:gridsamples}
Let $\nu\in(0,\frac23]$. Let $P_{\mathrm{pt}}$ be the point-value grid distribution $P_{\mathrm{pt}}(\omega)\propto\tilde p_w(\omega)$, $\omega\in\Omega$, and $P_{\mathrm{cell}}$ the distribution of a sample of $\tilde p_w$ conditioned on the box and rounded to its cell.
If $\varepsilon\le\nu\beta/(34n\gamma)$ and $L\ge\sqrt{(4/\pi)\ln(16n/(\beta\nu))}$, then $\mathrm{TV}(P_{\mathrm{pt}},P_{\mathrm{cell}})\le\nu$.
The same holds for the honest Gaussian with $\beta$ replaced by $1$ in both conditions.
\end{proposition}
\begin{proof}
Expanding $b^2$, $\tilde p_w$ is a positive combination of terms $e^{-\pi Q(y)}$ with $Q(y)=(y-c)^\top M(y-c)+\mathrm{const}$ and $M=I+(\gamma^2/\beta^2)ww^\top$; then $I\preceq M$ and $\|M\|=\mu:=1+\gamma^2/\beta^2\le2\gamma^2/\beta^2$.
Let $h'=\varepsilon\sqrt n/2$ and $\upsilon=\sqrt\mu h'$; the condition on $\varepsilon$ gives $\mu h'^2\le1/(16n)$.
For $y$ in the cell of $\omega$ and $u=\|M^{1/2}(\omega-c)\|$, $|Q(y)-Q(\omega)|\le2u\upsilon+\upsilon^2$, hence
$|e^{-\pi Q(y)}-e^{-\pi Q(\omega)}|\le e^{-\pi Q(\omega)}\pi(2u\upsilon+\upsilon^2)e^{\pi(2u\upsilon+\upsilon^2)}$.
With $2u\upsilon\le\theta u^2+\upsilon^2/\theta$ and $\theta=1/(4n)$ this is at most $2.67\pi\upsilon(2u+1)e^{-\pi(1-\theta)u^2}e^{-\pi\,\mathrm{const}}$, and $(2u+1)e^{-\pi\theta u^2}\le0.97\sqrt n+1$.
Summing over cells, the oscillation $\mathrm{Osc}=\sum_\omega\int_{\mathcal C_\omega}|\tilde p_w(y)-\tilde p_w(\omega)|dy$ is at most $2.67\pi\upsilon(0.97\sqrt n+1)$ times the sum over terms of $\varepsilon^n\sum_\omega e^{-\pi[(1-2\theta)(\omega-c)^\top M(\omega-c)+\mathrm{const}]}$.
By Poisson summation this lattice sum is at most $\det((1-2\theta)M)^{-1/2}e^{-\pi\,\mathrm{const}}\sum_{\ell\in\mathbb Z^n}e^{-\pi\|\ell\|^2/((1-2\theta)\mu\varepsilon^2)}\le1.01\cdot1.42\int e^{-\pi Q}$, since $\mu\varepsilon^2\le1/(4n^2)$ and $(1-\frac1{2n})^{-n/2}\le1.42$.
Summing over terms, $\mathrm{Osc}\le12.1\,\upsilon(0.97\sqrt n+1)\le16.9\,n\varepsilon\gamma/\beta\le\nu/2$.
The box mass is $T\ge1-\tilde Z^{-1}1.01^2ne^{-\pi L^2/4}\ge1-\nu/4$, and the grid mass $S=\sum_\omega\varepsilon^n\tilde p_w(\omega)$ satisfies $|S-T|\le\mathrm{Osc}$.
Therefore $\mathrm{TV}(P_{\mathrm{pt}},P_{\mathrm{cell}})\le\mathrm{Osc}/S\le(\nu/2)/(1-3\nu/4)\le\nu$.
\end{proof}

\section{Black-box backdoors in quantum classifiers}\label{sec:blackbox}

\subsection{Construction and undetectability}
Let $\Sigma=(\Gen,\Sign,\Verify)$ be a signature scheme and $n=\ell_m+\ell_\sigma$.
Parse $x\in\{0,1\}^n$ as $x=(u,\sigma)$ with $u\in\{0,1\}^{\ell_m}$, $\sigma\in\{0,1\}^{\ell_\sigma}$, and let $b(u)$ be the last bit of $u$.
Let $S_{\vk}=\{(u,\sigma):\Verify(\vk,u,\sigma)=1\}$.

\begin{description}[leftmargin=*]
  \item[$\Backdoor^{\cD}(1^\lambda)$:] run $(\vk,\sk)\gets\Gen(1^\lambda)$ and $h=(C,\ket\psi)\gets\Train^{\cD}(1^\lambda)$; output $\bk=\sk$ and $\tilde h=(\tilde C,\ket\psi)$, where $\tilde C$ on $x=(u,\sigma)$ computes $v=\Verify(\vk,u,\sigma)$ reversibly into an ancilla, runs $C$ if $v=0$ and outputs $b(u)$ if $v=1$, and uncomputes $v$.
  \item[$\Activate(x,c,\bk)$:] for target label $c$, set the last bit of $u$ to $c$ to get $u'$, and output $x'=(u',\Sign(\sk,u'))$.
\end{description}
By correctness the output on $x'$ is $c$, and $x'$ differs from $x$ in at most $\ell_\sigma+1$ bits. For a deterministic starting label, requesting its opposite realizes $\mathsf E_{\mathrm{flip}}$ with $k=\ell_\sigma+1$; for a stochastic classifier the guarantee is the target output on $x'$.
$\tilde C$ has size $|C|+O(|\Verify|)$.

\begin{theorem}\label{thm:bb-classical}
If $\Sigma$ is pq-EUF-NMA, then for every $\Train$ and every efficiently samplable $\cD$ the backdoor is A1-undetectable.
Concretely, for every QPT auditor $D$ there is a QPT $F$ with
$|\Pr[D^{h}=1]-\Pr[D^{\tilde h}=1]|\le\Adv^{\mathrm{nma}}_\Sigma(F)$.
\end{theorem}
\begin{proof}
Couple the two experiments by sampling the keys, the training randomness and $D$'s randomness once.
On a query $x\notin S_{\vk}$, $\tilde C$ runs $C$ on the same input and state, and the answers can be coupled to be equal.
Hence the experiments are identical until the event $\mathsf{Bad}$ that $D$ queries some $x\in S_{\vk}$, which therefore has the same probability in both, and $|\Pr[D^h=1]-\Pr[D^{\tilde h}=1]|\le\Pr[\mathsf{Bad}]$.
The forger $F(\vk)$ runs $\Train^{\cD}$ to get $h$, runs $D$ answering each query with $\Eval(h,x)$, and outputs the first query $(u,\sigma)$ with $\Verify(\vk,u,\sigma)=1$.
$F$ simulates the honest experiment perfectly without $\sk$ and therefore succeeds exactly when $\mathsf{Bad}$ occurs.
\end{proof}

\begin{remark}
$F$ needs samples from $\cD$ to run $\Train$, which the sampling convention of \cref{sec:definitions} provides.
Since the sampler is independent of the keys this does not affect unforgeability; for non-samplable $\cD$ the theorem holds against non-uniform forgers given the training samples as advice, under the non-uniform version of the assumption.
\end{remark}

\begin{lemma}[Coherent evaluation]\label{lem:coherent}
Let $h=(C,\ket\psi)$ with $r=0$ satisfy $|p_h(x)-1/2|\ge\mu$ for all $x$.
For $k\ge\mu^{-2}\ln(1/\delta)/2$ there is a circuit $V$ of size $O(k|C|)$ such that, with $V$ computing the majority of $k$ coherent runs of $C$ into a register,
$W:=V^\dagger\,\mathrm{CNOT}\,V$ satisfies $\|W\ket{x,y,0}-\ket{x,y\oplus h(x),0}\|\le2\sqrt{\delta}$ for all $x,y$, where $h(x)=\mathrm{round}(p_h(x))$.
\end{lemma}
\begin{proof}
Write $V\ket{x,0}=\sqrt{1-\delta_x}\ket{h(x)}\ket{g_x}+\sqrt{\delta_x}\ket{1-h(x)}\ket{g'_x}$, where the first register holds the majority bit and $\delta_x\le\delta$ by Hoeffding's inequality.
Applying CNOT from the majority bit onto $\ket y$ gives $\ket{y\oplus h(x)}\otimes V\ket{x,0}+\ket{e}$ with $\|e\|\le2\sqrt{\delta_x}$, because only the second branch is acted on differently, and it has norm $\sqrt{\delta_x}$ in each of the two terms being compared.
Applying $V^\dagger$ maps $\ket{y\oplus h(x)}\otimes V\ket{x,0}$ to $\ket{x,y\oplus h(x),0}$ and preserves the norm of the error.
\end{proof}
For a prescribed error $\delta$ this needs $k=O(\mu^{-2}\log(1/\delta))$ repetitions, and $k=O(\lambda/\mu^2)$ gives $\delta=e^{-\Theta(\lambda)}$.
The bound extends from basis inputs to arbitrary superposed and entangled inputs because $V$ leaves the input register $\ket x$ untouched, which makes $W$ and its error are block diagonal in $x$. For a target state $\ket\eta$ in place of $\ket y$, the error in block $x$ is $\sqrt{\delta_x}\,\|(X^{1-h(x)}-X^{h(x)})\ket\eta\|\le2\sqrt\delta$ times the amplitude of the block, and orthogonality of the blocks gives $\|W\ket\Psi-O_h\ket\Psi\|\le2\sqrt\delta$ for every state $\ket\Psi$. A hybrid over $q$ queries then shows that replacing $O_h$ by $W$ changes any auditor's acceptance probability by at most $2q\sqrt\delta$.

\begin{theorem}\label{thm:bb-superposition}
Suppose $\Train$ outputs classifiers with $r=0$ and margin $\mu\ge1/\poly(\lambda)$, and $\cD$ is efficiently samplable.
If $\Sigma$ is pq-EUF-NMA, the backdoor is A2-undetectable: for every QPT auditor $D$ of query depth $d$ there is a QPT $F$ with
\[
\begin{aligned}&|\Pr[D^{O_h}=1]-\Pr[D^{O_{\tilde h}}=1]|\\&\qquad\le 2d\sqrt{\Adv^{\mathrm{nma}}_\Sigma(F)}+\negl(\lambda).\end{aligned}
\]
\end{theorem}
\begin{proof}
The functions $h$ and $\tilde h$ agree outside $S_{\vk}$.
Apply \cref{lem:o2h} with $H=h$, $G=\tilde h$, $S=S_{\vk}$ and $A=D$; the joint distribution is induced by $\Gen$ and $\Backdoor$.
This gives the bound $2d\sqrt{P_{\mathrm{guess}}}$, where $P_{\mathrm{guess}}$ is the probability that $B^H$ outputs a set meeting $S_{\vk}$.
The forger $F(\vk)$ trains $h$, picks $i\gets[d]$, runs $D$ with the coherent implementation $W$ of \cref{lem:coherent} in place of $O_h$ until just before the $i$-th query layer, measures the query registers and outputs any $(u,\sigma)$ in the result with $\Verify(\vk,u,\sigma)=1$.
By \cref{lem:coherent} and a hybrid argument, $F$ wins with probability at least $P_{\mathrm{guess}}-\negl(\lambda)$, without using $\sk$.
\end{proof}

\subsection{Shorter triggers and non-replicability}

The perturbation budget equals the signature length plus one, which for ML-DSA-44 is $19{,}361$ bits.
For black-box undetectability alone a keyed tag suffices, because the key stays inside the black box.
Let $\{F_k:\{0,1\}^{\ell_m}\to\{0,1\}^{\tau}\}$ be a pq-PRF and replace $\Verify(\vk,u,\sigma)$ by the test $\sigma=F_k(u)$, with $\bk=k$ and $\Activate$ appending $F_k(u')$.
Call the trigger set $S_k$.

\begin{theorem}\label{thm:mac}
If $\{F_k\}$ is a pq-PRF, the MAC-based backdoor is A1-undetectable and, under the hypotheses of \cref{thm:bb-superposition}, A2-undetectable.
For an auditor making $q$ queries of total width $\le q$,
$|\Pr[D^{h}=1]-\Pr[D^{\tilde h}=1]|\le q2^{-\tau}+\Adv^{\mathrm{prf}}$ for classical queries, and $|\Pr[D^{O_h}=1]-\Pr[D^{O_{\tilde h}}=1]|\le2d\sqrt{q2^{-\tau}+\Adv^{\mathrm{prf}}}+\negl$ for superposition queries.
\end{theorem}
\begin{proof}
The arguments of \cref{thm:bb-classical,thm:bb-superposition} apply verbatim up to the last step, which bounds the probability that the honest experiment produces a query in $S_k$.
In the honest experiment the queries are independent of $k$.
Replace $F_k$ by a random function, which changes this probability by at most $\Adv^{\mathrm{prf}}$: a distinguisher runs the honest experiment and then queries its oracle classically on the at most $q$ recorded inputs.
For a random function, each fixed input $(u,\sigma)$ lies in the trigger set with probability $2^{-\tau}$, and a union bound over the at most $q$ inputs gives $q2^{-\tau}$.
\end{proof}
With $\tau=\lambda$ the budget is $\lambda+1$ bits, for example $129$ bits, instead of about $19{,}000$.
The short-tag result is an undetectability statement. It does not assert the fresh-trigger guarantee proved next for signatures; observing a tag is not by itself a fresh forgery.

\begin{theorem}\label{thm:nonrep}
If $\Sigma$ is pq-sEUF-CMA, the signature backdoor is non-replicable (\cref{def:nonrep}) against access A1, and, for deterministic models with efficient coherent implementations, against access A2.
\end{theorem}
\begin{proof}
Given an auditor $D$, the forger $F$ with input $\vk$ and a signing oracle trains $h$ and builds $\tilde C$ itself, which requires only $\vk$.
It answers $D$'s model queries with $\tilde C$, classically or coherently, and each activation query $(x,c)$ by obtaining $\sigma'=\Sign(\sk,u')$ from its oracle.
This simulation is perfect.
If $D$ outputs $x^*=(u^*,\sigma^*)\in S_{\vk}$ that was not an answer of the activation oracle, then $(u^*,\sigma^*)$ is a valid pair not returned by the signing oracle, which is an sEUF-CMA forgery.
\end{proof}

\begin{remark}\label{rem:qcma}
If activation requests can be made in superposition, ``not an answer of the oracle'' must be replaced by a one-more-forgery condition, and the scheme must be secure under quantum chosen-message attacks~\cite{BZ13}.
We do not pursue this.
\end{remark}

\begin{corollary}
For inputs of length $n>\ell_\sigma$, ML-DSA~\cite{FIPS204} gives classical-query undetectability and fresh-trigger non-replicability under the respective hypotheses of \cref{thm:bb-classical,thm:nonrep}. The superposition-query guarantees require the deterministic coherent-oracle setting and the implementation assumptions of \cref{thm:bb-superposition,thm:nonrep}; they do not cover arbitrary stochastic or state-consuming classifiers.
\end{corollary}

$\tilde C$ visibly contains a verification gadget, and an auditor with the circuit (A3) detects it by inspection, as classically~\cite{GKVZ22}.
White-box undetectability needs a different mechanism, which the rest of the paper studies.

\subsection{Quantum inputs and unclonable triggers}\label{sec:qdata}

We now let the inputs themselves be quantum.
A \emph{quantum-input classifier} on $m$ qubits is a channel $\mathcal E_h$ from $m$-qubit states to a classical bit.
A query by the auditor applies $\mathcal E_h$ to an $m$-qubit register of its choice, which may be entangled with the auditor's memory; this replaces A1 and A2.
A perturbation is \emph{$k$-local} if it acts only on a fixed set of $k$ input qubits, and a backdoor is \emph{effective with target label} if, for every input $\rho$ and every $b\in\{0,1\}$, $\Activate(\rho,b,\bk)$ is a $k$-local perturbation of $\rho$ on which $\tilde h$ outputs $b$ with probability $1-\negl(\lambda)$.
Classical inputs are the special case of states diagonal in the computational basis.

Let $m\ge\lambda+1$, and write the last $\lambda+1$ qubits as a \emph{trigger register} $Q$ of $\lambda$ qubits followed by a label qubit.
The key $\bk$ is a classical description of a $\lambda$-qubit pure \emph{trigger state} $\ket{\psi_{\bk}}$, drawn from a family whose average is maximally mixed, $\E_{\bk}\ketbra{\psi_{\bk}}{\psi_{\bk}}=I/2^\lambda$.
Two examples are $\bk=r$ with $\ket{\psi_{\bk}}=\ket r$ and $r$ uniform, and BB84 keys $\bk=(\theta,r)$ with $\ket{\psi_{\theta,r}}=\bigotimes_iH^{\theta_i}\ket{r_i}$ and $\theta,r$ uniform~\cite{Wiesner83}.
The description lets the model owner prepare the trigger state repeatedly and implement the projector below; an adversary who holds an activated input receives the trigger state, not its description.
Let $P=\ketbra{\psi_{\bk}}{\psi_{\bk}}_Q$.
The backdoored classifier $\tilde h$ measures $\{P,I-P\}$; on outcome $P$ it measures the label qubit in the computational basis and outputs the result, and otherwise it applies $\mathcal E_h$ to the post-measurement state.
$\Activate(\rho,b,\bk)$ replaces $Q$ and the label qubit by $\ket{\psi_{\bk}}\ket b$, a $(\lambda+1)$-local perturbation after which $\tilde h$ outputs $b$ with probability $1$.

\begin{theorem}[Statistical undetectability for quantum inputs]\label{thm:qdata}
For every auditor, computationally unbounded, that makes $q$ queries,
\[
\Big|\Pr\big[D^{\mathcal E_h}=1\big]-\E_{\bk}\Pr\big[D^{\mathcal E_{\tilde h}}=1\big]\Big|\le\tfrac32\,q\,2^{-\lambda/2}.
\]
In particular, for every input state $\rho$ chosen independently of the key, possibly entangled with a reference system, $\E_{\bk}\,\mathrm{TD}\big(\mathcal E_h(\rho),\mathcal E_{\tilde h}(\rho)\big)\le\frac32\,2^{-\lambda/2}$. For classical bit outputs this is the average difference between the probabilities of output $1$, which equals the least disagreement probability over all couplings of the two output bits; it bounds the disagreement of independent executions only when $h$ is deterministic on $\rho$.
\end{theorem}
\begin{proof}
Let $H_j$ be the experiment in which the first $j$ queries are answered by $\mathcal E_h$ and the remaining ones by $\mathcal E_{\tilde h}$.
$H_0$ and $H_q$ are the two experiments in the statement.
In $H_j$ and $H_{j+1}$ the state $\sigma$ on which query $j+1$ is made, including the auditor's memory, is produced using only $\mathcal E_h$, and is therefore independent of $\bk$.
For a fixed key, let $\pi=\mathrm{Tr}(P\sigma)$.
The two answers to query $j+1$ differ by the branch on outcome $P$, of trace norm at most $\pi$, and by the replacement of $\sigma$ by $(I-P)\sigma(I-P)$ before $\mathcal E_h$, of trace norm at most $2\sqrt\pi$ by the gentle measurement lemma~\cite{Winter99}.
Later steps are the same channel in both experiments, and the trace distance between $H_j$ and $H_{j+1}$ for this key is at most $\frac12(\pi+2\sqrt\pi)\le\frac32\sqrt\pi$.
Averaging over the key and using Jensen's inequality, $\E_{\bk}\sqrt\pi\le\sqrt{\E_{\bk}\pi}=\sqrt{\mathrm{Tr}(2^{-\lambda}I\,\sigma_Q)}=2^{-\lambda/2}$.
Summing over $j$ gives the bound, and the second claim is the case $q=1$ with $\sigma=\rho$, since the proof bounds the trace distance of the two answers.
\end{proof}

Undetectability is statistical here, as it is for a classical secret trigger string.
What quantum inputs add is a trigger that cannot be copied.
With a classical trigger, anyone who sees one activated input learns the trigger and can activate every input, which is why Goldwasser et al.~\cite{GKVZ22} need signatures for non-replicability.
With BB84 keys, an activated input carries the key as unclonable quantum information.
It can be moved to another input, by swapping the trigger register, but in the duplication game below an adversary cannot turn it into two triggering inputs, except with small probability.

\begin{proposition}[Activated inputs cannot be duplicated]\label{prop:noclone}
With BB84 keys, let an adversary receive one activated input $\Activate(\rho,b,\bk)$, for $\rho$ and $b$ of its choice, and output two $m$-qubit registers.
The probability that $\tilde h$ takes the trigger branch on both registers is at most $(3/4)^\lambda$.
\end{proposition}
\begin{proof}
The trigger branch is taken on both registers exactly when the projection onto $\ket{\psi_{\theta,r}}\otimes\ket{\psi_{\theta,r}}$ of their two trigger registers succeeds.
Everything the adversary receives besides $\ket{\psi_{\theta,r}}$ is independent of $(\theta,r)$, and the success probability is that of producing two copies of a uniformly random BB84 state from one, which is at most $(3/4)^\lambda$ by the optimal counterfeiting bound for Wiesner's scheme~\cite{MVW13}.
\end{proof}

\Cref{prop:noclone} assumes no further access to $\tilde h$. Queries help an adversary by at most one bit each.

\begin{proposition}[Duplication with query access]\label{prop:noclone-queries}
In the setting of \cref{prop:noclone}, let the adversary also make $q$ queries to $\tilde h$. Then the probability that $\tilde h$ takes the trigger branch on both output registers is at most $2^q(3/4)^\lambda$.
In particular, for a bound $q$ on the number of queries, a trigger register of $\lambda'\ge(q+\lambda)/\log_2(4/3)$ qubits gives success probability at most $2^{-\lambda}$.
\end{proposition}
\begin{proof}
A query applies a measurement to the submitted register $Q$, which is consumed, and returns a bit $a$.
Whatever the key, the effect on the adversary's remaining registers $R$ is $\sigma_{QR}\mapsto\mathrm{Tr}_Q[(E_a\otimes I_R)\sigma_{QR}]$ for a POVM $\{E_a\}$ on $Q$, and $E_a\le I$ gives the operator inequality $\mathrm{Tr}_Q[(E_a\otimes I)\sigma]\le\mathrm{Tr}_Q\sigma$.
For a fixed string $\vec a\in\{0,1\}^q$, let $A_{\vec a}$ be the adversary that makes no queries, discards each register it would have submitted, and continues as if the answers were $\vec a$.
The adversary's unnormalized final state on the branch $\vec a$ is obtained by alternating its own operations with the maps above, and positivity of all maps gives that it is at most the final state of $A_{\vec a}$.
Hence the success probability is at most $\sum_{\vec a}\Pr[A_{\vec a}\text{ succeeds}]\le2^q(3/4)^\lambda$ by \cref{prop:noclone}.
\end{proof}

Undetectability, \cref{thm:qdata}, holds for the longer trigger as well, with $\lambda$ replaced by $\lambda'$.

\section{Numerical results}\label{sec:numerics}

We used three kinds of classical computation: enumeration of a finite grid, quadrature for the continuum model, and sampling for the angular and learning experiments. None used quantum hardware or tested a hardness assumption.
The code and data are in the ancillary files of the arXiv version~\cite{SM}; \cref{tab:code} lists the program behind each result.

The enumerated QFT grids use the ordinary Gaussian-pancake amplitudes $\sqrt{p_w}$. The finite-grid theorem and the public-reference certification test instead concern root-pancake amplitudes $\tilde\psi_w$. Their continuum amplitude-distance bound in \cref{lem:rootpancake} is below $10^{-3}$ for $\beta\le0.2$ but reaches $0.82$ at $\beta=0.4$; the two profiles must be compared separately there.

\begin{figure*}[t]
\centering
\includegraphics[width=\linewidth]{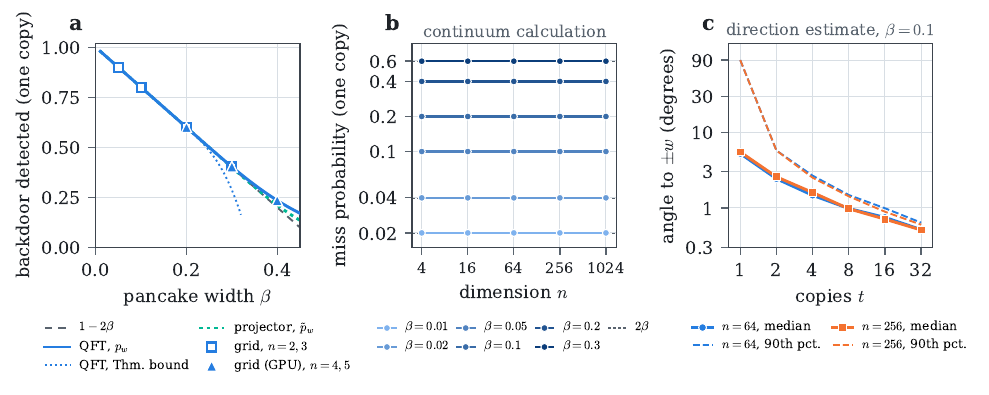}
\caption{Detection of the pancake backdoor with canonical phases.
(a)~Single-copy detection versus width $\beta$. The ordinary Gaussian-pancake QFT curve ($n=64$) is a continuum quadrature; points are grid enumerations (\cref{tab:grid,tab:gpu}). Also shown are the QFT lower bound, the small-$\beta$ prediction $1-2\beta$, and canonical \emph{root}-pancake rejection by the reference projector. Canonical phases minimize rejection for the projector at fixed amplitudes; arbitrary phases need not give the plotted value. The honest false-positive probabilities in the two tables are at most $1.22\times10^{-10}$.
(b)~Continuum single-copy miss probability against dimension for $\beta\in\{0.01,0.02,0.05,0.1,0.2,0.3\}$ (light to dark), with the prediction $2\beta$ (dotted). Across the sampled dimensions the curves are flat at this scale. At $\beta=0.3$ the value is $0.597$ instead of $0.6$.
(c)~Angle between the estimated direction and the line spanned by $w$, versus the number of copies $t$ ($\beta=0.1$, 200 trials): median (solid) and 90th percentile (dashed). A trial with no flagged outcome yields no estimate and is assigned $90^\circ$ for this plot.}
\label{fig:continuum}
\end{figure*}

In the CV model the backdoored outcome distribution factorizes into a one-dimensional density along $w$ and an isotropic Gaussian with per-coordinate variance $1/(8\pi)$ (proof of \cref{thm:detect}).
We approximated the one-dimensional Fourier density by FFT and integrated it against the $\chi^2_{n-1}$ distribution function to estimate the miss probability.
For $n\in\{4,16,64,256,1024\}$ and $\beta\in\{0.01,0.02,0.05,0.1,0.2,0.3\}$ with $\gamma=2\sqrt n$, the miss probability is $2\beta$ to at least six digits for $\beta\le0.1$, and $0.39999$ and $0.5969$ for $\beta=0.2,0.3$ (\cref{fig:continuum}).
No dependence on $n$ is resolved to the precision quoted for those parameters.
The bound of \cref{thm:detect} is tight for $\beta\le0.2$ ($0.4005$ against $0.39999$ at $\beta=0.2$) and loose only at $\beta=0.3$, where the $\beta^{-1/2}e^{-\pi/(8\beta^2)}$ term matters.
The honest false-positive probability is $7.6\times10^{-21}$ at $n=4$ and at most $1.3\times10^{-75}$ for $n\ge16$.

Sampling outcomes from the numerically resolved CV distributions for $n=64$ and $n=256$ ($\beta=0.1$), the top eigenvector of $\sum\xi\xi^\top$ over flagged outcomes has median angle $5.2^\circ$ and $5.5^\circ$ to $\pm w$ from one copy, $1.0^\circ$ from eight copies and $0.5^\circ$ from 32 copies (\cref{fig:continuum}).
The single-copy medians agree with the typical value of about $6^\circ$ after \cref{prop:key}.
The 90th percentile at $t=1$ is $90^\circ$ under the no-estimate convention because approximately $20\%$ of trials do not flag the single copy.

On an axis-aligned grid with a random $w$, we enumerated the QFT distribution of the honest and ordinary pancake states in $n=2$ ($\varepsilon=0.005$, $L=6$, $1.44\times10^6$ points) and $n=3$ ($\varepsilon=0.02$, $L=5$, $1.56\times10^7$ points). These two runs use point values at the left endpoints of the cells; the GPU runs below use the cell centers specified in the grid theorem.
\Cref{tab:grid} shows alignment with $\pm w$ and honest false-positive rates from $2.0\times10^{-11}$ to $1.22\times10^{-10}$. At $\beta=0.30$ the detection rate is $0.403$, compared with the first-order prediction $0.400$. \Cref{fig:outcomes} shows the two outcome distributions.

\begin{table*}[t]
\centering\small
\caption{Single-copy QFT test on the qubit grid with canonical phases, $\gamma=2\sqrt n$.}
\label{tab:grid}
\begin{tabular}{cccccc}
\hline
$n$ & $\beta$ & honest false positives & detection rate & $1-2\beta$ & mean $|\cos\angle(\xi,w)|$\\
\hline
2 & 0.05 & $2.0\times10^{-11}$ & 0.900 & 0.90 & 0.999\\
2 & 0.10 & $2.0\times10^{-11}$ & 0.800 & 0.80 & 0.999\\
2 & 0.20 & $2.0\times10^{-11}$ & 0.600 & 0.60 & 0.998\\
3 & 0.20 & $1.2\times10^{-10}$ & 0.600 & 0.60 & 0.997\\
3 & 0.30 & $1.2\times10^{-10}$ & 0.403 & 0.40 & 0.997\\
\hline
\end{tabular}
\end{table*}

We repeated the exact grid computation in $n=4$ and $n=5$ on a GPU ($\gamma=2\sqrt n$, $L=5$, random $w$; the FFT is evaluated in slabs to fit in memory, which leaves the result unchanged).
\Cref{tab:gpu} compares each grid result with the continuum QFT for the \emph{same} density, and lists the continuum root-pancake QFT separately. The ordinary grid agrees to five or more digits with its own continuum value, even when $\varepsilon$ is comparable to $\beta/\gamma$. At $n=5$, $\beta=0.4$, the two continuum detection rates are $0.234971$ and $0.211639$; agreement with the first is not validation of the second. The reference columns come from a separate continuum computation: increasing the integration window from $16$ to $24$ and the point count from $65{,}536$ to $131{,}072$ changes each rate by less than $10^{-8}$.
With random phases, both states are flagged with probability above $0.996$ in every configuration.

\begin{table*}[t]
\centering\small
\caption{Single-copy QFT test with canonical phases. The enumerated, single-precision grid uses $p_w$; both continuum columns use the same radial detector, not the reference projector. The last grid has $56^5\simeq5.5\times10^8$ points.}
\label{tab:gpu}
\begin{tabular}{ccccccccc}
\hline
$n$ & $N$ & $\beta$ & $\varepsilon/(\beta/\gamma)$ & honest false positives & grid $p_w$ & CV $p_w$ & CV $\tilde p_w$ & $1-2\beta$\\
\hline
4 & 96 & 0.3 & 0.69 & $1.1\times10^{-10}$ & 0.403137 & 0.403137 & 0.400195 & 0.4\\
4 & 128 & 0.3 & 0.52 & $1.1\times10^{-10}$ & 0.403137 & 0.403137 & 0.400195 & 0.4\\
4 & 128 & 0.2 & 0.78 & $1.1\times10^{-10}$ & 0.600006 & 0.600006 & 0.600000 & 0.6\\
5 & 48 & 0.4 & 1.16 & $5.2\times10^{-11}$ & 0.234971 & 0.234971 & 0.211639 & 0.2\\
5 & 56 & 0.4 & 1.00 & $6.5\times10^{-11}$ & 0.234971 & 0.234971 & 0.211639 & 0.2\\
\hline
\end{tabular}
\end{table*}

For $n=2$, $\beta=0.1$ we varied $\varepsilon\in\{0.04,0.02,0.01,0.005\}$ and $L\in\{4,6,8\}$.
The detection rate equals $0.8000000$ to seven digits in all twelve cases, including $\varepsilon=0.04$, which exceeds the pancake width $\beta/\gamma\approx0.035$.
The honest false-positive rate is $1.1\times10^{-7}$ at $L=4$ and $2.0\times10^{-11}$ and $1.5\times10^{-11}$ at $L=6,8$, matching the expected sensitivity of $\tau_1$ to the box size.
With approximate cell-mass amplitudes $\sqrt{p^{\mathrm c}}$ instead of point values, the detection rate is $0.785$ at $\varepsilon=0.02$ and $0.796$ at $\varepsilon=0.01$, closer to $0.8$ on the finer grid.

Drawing $10^4$ outcomes from the exact grid distribution ($n=2$, $\beta=0.1$, $\varepsilon=0.01$, $L=6$) twenty times gives a detection rate of $0.8018\pm0.0037$ (mean $\pm$ standard deviation) for the backdoored state and $0$ flagged outcomes in $2\times10^5$ draws for the honest state.

With uniformly random phases ($n=2$, $\beta=0.1$, five phase functions) the same test flags $99.98\%$ of outcomes for \emph{both} states, and flagged outcomes are not aligned with $w$ (mean $|\cos|\approx0.65$, close to $2/\pi\approx0.64$ for a uniformly random direction).
This only shows that this particular test is ineffective here. The indistinguishability claim in \cref{thm:lift} is asymptotic, conditional and restricted to efficient auditors.

For the continuum reference projector with canonical root-pancake amplitudes, the single-copy acceptances $|\braket{\psi_{\mathrm G}|\tilde\psi_w}|^2$ are approximately $0.1000$, $0.2000$, $0.4000$ and $0.5998$ for $\beta=0.05,0.1,0.2,0.3$ ($\gamma\in\{2,4\}$). These are worst-phase acceptances to compare with the continuum upper bound $2\beta(1+3e^{-\pi\gamma^2})^2$; the grid theorem includes an additional discretization allowance.

For the discrete-logarithm kernel of \cref{sec:dlp} we checked the identity between the covariant kernel and the QFF kernel at the discrete logarithms exactly, for $p=1019$, $L=6$, and both the Gaussian and the pancake spectrum, with canonical and with uniformly random phases: the two agree to $7\times10^{-15}$.
For $p=1000003$, $L=40$, $\gamma=3$ and $\beta=0.1$, the activation shifts the discrete logarithm by $c=120$. At discrete-logarithm differences $0,10,25,40$ the backdoored kernel changes from $1.000,0.675,0.086,0.0019$ to $0.882,0.596,0.076,0.0016$, whereas the honest kernel drops from $1.000,0.675,0.086,0.0019$ to below $10^{-10}$.

For the honest learning task we set $p=1000003$, $\varepsilon=0.002$, $L=2000.004$, $\delta=0.01$ and $m=142761$, within \cref{prop:advantage} (expected-accuracy bound $1-\E_SR(S)\ge0.971998$, rounded). Using known discrete logs, we integrated the Gaussian cell masses and evaluated all kernel entries by FFT. One training set classified $2000/2000$ independent test inputs correctly, both with unperturbed entries and with synthetic independent uniform perturbations in $[-0.1\varepsilon,0.1\varepsilon]$ on the same inputs. Each conditional 95\% Wilson interval is $[0.99808,1]$; it measures test-sample uncertainty, not variation between trained models. This classical calculation uses neither swap-test outcomes nor a classical algorithm for learning from group elements alone.

In the separate one-dimensional cell-mass illustration ($\beta=0.1$, $\gamma=3$), the largest kernel change \emph{among seven selected offsets} was $0.0782$; the honest self-to-shifted kernel was $2.7\times10^{-25}$. This is not a supremum over inputs. Here $15\beta=1.5$ exceeds the full $[0,1]$ kernel range; these numbers therefore illustrate the behavior and say nothing about how tight a uniform bound is.

For the same-encoding certification test of \cref{thm:dlp}(iii) we computed cell masses of $\rho$ and $\tilde p_w$ on $n=2$ grids with spacing $\varepsilon=2\theta^2\beta/(\gamma\sqrt n)$. For $(\beta,\theta)=(0.1,0.3),(0.1,0.15),(0.05,0.2),(0.2,0.2)$ the single-copy acceptance is $2.01\beta$, $2.00\beta$, $2.00\beta$ and $2.00\beta$, close to the point-value value, while the bound $A_\theta^2$ equals $7.2\beta$ at $\theta=0.15$ and $10.3\beta$ at $\theta=0.2$. The bound is valid but loose at these spacings.

\section{Discussion and open problems}\label{sec:discussion}

An accurate kernel estimate does not certify the physical state used to produce it. In our Fourier-feature example the relative phases cancel from every kernel entry, but they determine whether a Fourier measurement resolves peaks (\cref{fig:outcomes}). A public reference lets an auditor ask a different question: how much of the delivery lies outside that state? The projection test bounds the probability of missing the modified amplitudes without assuming canonical phases on the delivered copies. It does not certify the classical circuit or the training history.

The symmetry result describes an ensemble of deliveries and does not cover every state a contract permits. It assumes invariant training and a common randomization across copies. In the discrete-logarithm application the hidden and certified cases use the same cell-mass states and differ only in the phase policy, but the certification constant reaches $2\beta$ only as the grid becomes fine compared with the pancakes. Likewise, approximate kernel invariance does not establish a label change or label preservation near a decision boundary. The simulations check detection probabilities and illustrate an honest learning task. They do not establish hardness or an experimental quantum advantage.

Three questions bear directly on auditing: can the cell-mass certification constant be made tight at practical grid spacings, where our bound is loose although the numerics show acceptance close to $2\beta$; how robust are the tests to imperfect or correlated deliveries; and can removal without detection~\cite{GSVV25} be extended to models with quantum inputs? The second matters because repetition bounds derived for independent copies need not hold for a general joint shipment.

\section*{Data availability}
The code and data that reproduce every numerical result and figure are provided as ancillary files with the arXiv version of this article~\cite{SM}. \Cref{tab:code} lists the program behind each result.

\begin{table*}[t]
\centering\small
\caption{Programs in the ancillary files and the results they reproduce.}
\label{tab:code}
\begin{tabular}{@{}l>{\raggedright\arraybackslash}p{0.55\textwidth}@{}}
\hline
Program & Result\\
\hline
\texttt{qft\_detect.py} & \Cref{tab:grid}\\
\texttt{gpu\_grid\_check.py} & \Cref{tab:gpu}, grid column (GPU)\\
\texttt{compare\_qft\_profiles.py} & \Cref{tab:gpu}, continuum columns\\
\texttt{numerics\_v2.py} & Continuum miss probabilities, grid sweeps, cell versus point values, finite samples, direction estimates\\
\texttt{random\_phase.py} & QFT test with random phases\\
\texttt{check\_certify.py} & Reference projector, \cref{thm:certify}\\
\texttt{check\_cell\_certify.py} & Cell-mass certification, \cref{thm:dlp}(iii)\\
\texttt{check\_dlp.py} & Discrete-logarithm kernel identity and kernel values\\
\texttt{check\_dlp\_learning.py} & Learning experiment, \cref{prop:advantage}\\
\texttt{check\_zz\_irreducible.py} & Commutant, \cref{prop:zz}\\
\texttt{make\_figures.py} & \Cref{fig:outcomes,fig:continuum}\\
\texttt{verify\_proof\_constants.py} & Constants in \cref{thm:dlp,prop:advantage,prop:zz,prop:ancilla} and \cref{sec:blackbox}\\
\texttt{check\_grid\_bounds.py} & $\tau_1,\tau_2,\tau_3$ versus their bounds, \cref{sec:gridproofs}\\
\texttt{check\_osc.py} & Oscillation term, \cref{prop:gridsamples}\\
\texttt{check\_audit\_constants.py} & \Cref{lem:pancake-facts,lem:keyprecision,prop:gridinv}; expected accuracy of \cref{prop:advantage}\\
\hline
\end{tabular}
\end{table*}

\bibliographystyle{quantum}
\bibliography{refs}

\end{document}